\pdfoutput=1
\documentclass[
	style=prl, 
	british, 
	references={arXiv_v1}, 
	preprint={
		contents, 
		compression, 
	},
	prd={ 
		nofootinbib, 
	},
	prl={ 
		longbibliography, 
		nofootinbib, 
		floatfix, 
	},
	jhep={
		contents, 
		compression, 
	},
]{preprint}

\newcommand{\PV}{\mathrm{PV}} 
\newcommand{\dbar}{\bar\partial}
\newcommand{\DCh}{\mathrm{DC}^{\mathrm{h}}} 
\newcommand{\BVb}{\mathrm{BV}^{\Box}}

\begin{document}

	\hypersetup{
		pdftitle = {Supergravity and Its Twists from the Double Copy},
		pdfauthor = {Leron Borsten,Mehran Jalali Farahani,Branislav Jurco,Hyungrok Kim,Christian Saemann,Martin Wolf},
		pdfkeywords = {}
	}

	\date{\today}

	\email{l.borsten@herts.ac.uk,m.jalalifarahani@surrey.ac.uk,branislav.jurco@mff.cuni.cz,h.kim2@herts.ac.uk,c.saemann@hw.ac.uk,m.wolf@surrey.ac.uk}


	\title{Supergravity and Its Twists from the Double Copy}

	\author[a]{Leron~Borsten\,\orcidlink{0000-0001-9008-7725}}
	\author[b]{Mehran~Jalali~Farahani\,\orcidlink{0009-0002-8282-9316}}
	\author[c]{Branislav~Jur{\v c}o\,\orcidlink{0000-0001-7782-2326}}
	\author[a]{Hyungrok~Kim\,\orcidlink{0000-0001-7909-4510}}
	\author[d]{Christian~Saemann\,\orcidlink{0000-0002-5273-3359}}
	\author[b]{Martin~Wolf\,\orcidlink{0009-0002-8192-3124}}

	\affil[a]{Centre for Mathematics and Theoretical Physics,\\ Department of Physics, Astronomy, and Mathematics,\\ University of Hertfordshire, Hatfield AL10 9AB, United Kingdom}
	\affil[b]{School of Mathematics and Physics,\\ University of Surrey, Guildford GU2 7XH, United Kingdom}
	\affil[c]{Mathematical Institute, Faculty of Mathematics and Physics,\\ Charles University, Prague 186 75, Czech Republic}
	\affil[d]{Maxwell Institute for Mathematical Sciences, Department of Mathematics,\\ Heriot--Watt University, Edinburgh EH14 4AS, United Kingdom}

	\abstract{We show that the double copy relates the twists of supersymmetric gauge theories to those of supergravity. Concretely, we construct a manifestly local derived double copy that commutes with twisting. Ten-dimensional super Yang--Mills theory yields type IIB supergravity plus Ramond--Ramond zero modes, and its holomorphic twist yields Bershadsky--Cecotti--Ooguri--Vafa (BCOV) theory, the closed string field theory of the topological B-model. This proves the classical Costello--Li conjecture on twisted type IIB supergravity in flat space for all holomorphic supercharges twisting both factors.}

	\acknowledgements{We thank Julian Kupka, Ingmar Saberi, and Charles Strickland-Constable for helpful discussions.}

	\declarations{
		\textbf{Funding.}
		MJF acknowledges support from STFC Consolidated Grant ST/X000656/1, BJ from GA{\v C}R Grant 26-23375S, CS from STFC Consolidated Grant UKRI4228, and MW from STFC Consolidated Grant UKRI4241.\\[5pt]
		\textbf{AI usage statement.}
		The authors used large language models as an aid in developing and checking some of the proofs and calculations, and in improving the clarity of the exposition. They verified every AI-assisted argument, revised the final text, and take full responsibility for the contents of the manuscript.\\[5pt]
		\textbf{Data statement.}
		No additional research data were generated or used beyond those presented and cited in this manuscript.\\[5pt]
		\textbf{Licence statement.}
		For the purpose of open access, the authors have applied a Creative Commons Attribution (CC-BY) license to any author-accepted manuscript version arising.
	}

	\begin{body}

		\paragraph{Introduction.}
		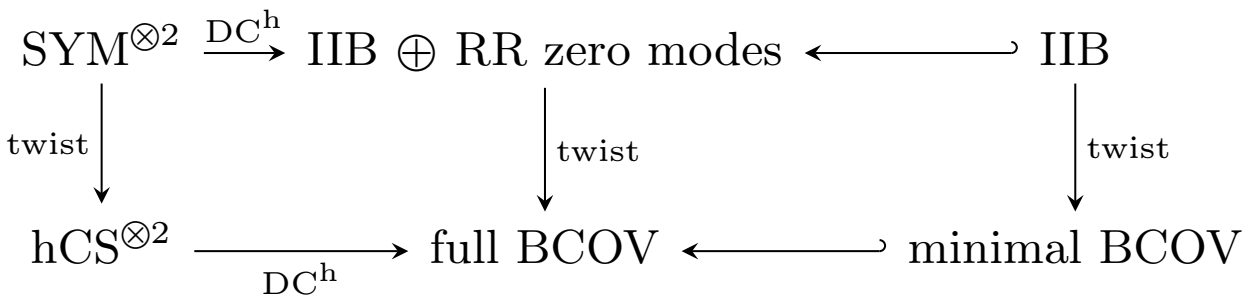
\begin{figure}[t]
			\centering
			\begin{tikzcd}[column sep=1.7em,row sep=2.4em,ampersand replacement=\&]
				\text{SYM}^{\otimes2}\arrow[r,"\DCh"]\arrow[d,"\text{twist}"'] \& \text{IIB}\,\oplus\,\text{RR zero modes}\arrow[d,"\text{twist}"] \& \text{IIB}\arrow[l,hook']\arrow[d,"\text{twist}"]\\
				\text{hCS}^{\otimes2}\arrow[r,"\DCh"'] \& \text{full BCOV} \& \text{minimal BCOV}\arrow[l,hook']
			\end{tikzcd}
			\caption{Double copy and twisting for ten-dimensional super Yang--Mills (SYM) theory, whose holomorphic twist is holomorphic Chern--Simons (hCS) theory. The left square commutes by \cref{obs:twist}. The direct sum holds for the free fields, but not for the interacting theories. The hooked arrows are inclusions, up to equivalence, that omit the RR zero modes; the right square, for supercharges twisting both factors, commutes up to equivalence, see \cref{obs:IIB,obs:CL}.}\label{fig:square}
		\end{figure}

		The \emph{double copy}~\cite{Kawai:1985xq,Bern:2008qj,Bern:2010ue,Bern:2010yg} constructs gravitational scattering amplitudes from products of gauge theory data, see~\cite{Carrasco:2015iwa,Borsten:2015pla,White:2017mwc,Bern:2019prr,Borsten:2020bgv,Adamo:2022dcm} for reviews. In this sense, gravity is the \emph{square} of gauge theory. Which of the rich phenomena exhibited by gauge theories, then, are inherited by gravity under the double copy, and how do they manifest themselves?

		For instance, if the gauge theory is supersymmetric, it contains protected sectors, which are captured by much simpler topological or holomorphic theories and often allow for exact results. These sectors are isolated by \emph{twisting}~\cite{Witten:1988ze,Johansen:1994aw,Kapustin:2006hi,Costello:2011np,Saberi:2019ghy,Elliott:2020ecf,Jonsson:2024uyr}. Supergravity theories can also be twisted~\cite{Anselmi:1992tj,Anselmi:1992tz,Baulieu:2012jj,Costello:2016mgj,Saberi:2021weg}, in some cases yielding a protected sector with a unique quantization, even though the theory is non-renormalizable~\cite{Costello:2015xsa,Costello:2016mgj}. It is therefore natural to ask if the protected sectors of gravity are the squares of those of gauge theory. In this Letter, we show that this is indeed the case: classically, twisting commutes with a suitably formulated double copy.

		This is not obvious because the two kinds of twisting are rather different constructions. \emph{Witten twisting} is an external operation: it adds a nilpotent supercharge $Q$, i.e.~the generator of a global symmetry of the gauge theory, to the Becchi--Rouet--Stora--Tyutin (BRST) differential~\cite{Becchi:1975nq,Tyutin:1975qk}. \emph{Supergravity twisting}~\cite{Anselmi:1992tj,Anselmi:1992tz,Baulieu:2012jj,Costello:2016mgj}, on the other hand, is inner: it assigns a vacuum expectation value (VEV) to a field of the theory itself, the bosonic ghost of local supersymmetry, which is part of the field content in the Batalin--Vilkovisky (BV) formalism~\cite{Batalin:1981jr,Batalin:1984jr}. Our key observation is that the double copy turns the former into the latter because the Witten twist can be realized as an action of the kinematic Lie algebra.

		Recall that the double copy is underpinned by colour--kinematics duality~\cite{Bern:2008qj,Bern:2010ue,Bern:2010yg}: the gauge theory amplitudes admit kinematic numerators that obey the same Jacobi identities as the colour factors. This hints at a \emph{kinematic Lie algebra}~\cite{Monteiro:2011pc,Reiterer:2019dys} with a Lie bracket $\{-,-\}$ on the fields. For super Yang--Mills (SYM) theory with gluon $A$ and gluino $\psi$, we find that the bracket with a constant, commuting spinor $\chi$ in the position of the gluino is
		\begin{equation}\label{eq:susy}
			\{\chi,A\}\ =\ \tfrac12F_{\mu\nu}\gamma^{\mu\nu}\chi\eand\{\chi,\psi\}_\mu\ =\ \chi\gamma_\mu\psi~,
		\end{equation}
		where $F_{\mu\nu}=\partial_\mu A_\nu-\partial_\nu A_\mu$. These are the linearized supersymmetry transformations. That is, \emph{if a kinematic Lie algebra exists, then supersymmetry is the action of a constant gluino in this algebra, and thus inner}. The Witten twist can then be implemented within the kinematic Lie algebra. The double copy replaces the colour Lie algebra by a second kinematic Lie algebra, and it inherits the twist if the latter is compatible with the kinematic algebra, see \cref{obs:twist}. Moreover, the product of a gluino with a ghost of the second factor is a ghost of local supersymmetry, cf.~\cite{Anastasiou:2014qba}. Hence, the supercharges of the gauge theory become VEVs of this ghost in supergravity.

		The most prominent example is SYM theory in ten dimensions, whose double copy is type IIB supergravity. The holomorphic twist of the former is holomorphic Chern--Simons (hCS) theory on $\IC^5$~\cite{Baulieu:2010ch,Elliott:2020ecf}. For the latter, Costello and Li~\cite{Costello:2016mgj} conjectured that the twist is minimal Bershadsky--Cecotti--Ooguri--Vafa (BCOV) theory, a truncation of the closed string field theory of the topological B-model~\cite{Bershadsky:1993ta,Bershadsky:1993cx,Costello:2012cy}. This \emph{Costello--Li twist} underlies twisted holography~\cite{Costello:2018zrm,Costello:2020jbh}, which provides access to a protected sector of the AdS/CFT correspondence, and there are related results and conjectures for other supergravities~\cite{Costello:2016nkh,Costello:2019jsy,Costello:2021kiv,Raghavendran:2021qbh,Eager:2021ufo,Hahner:2023kts,Ashmore:2025fxr,Kupka:2026usx,Jonker:2026cok}. A match is known at the free level (for one type of supercharge)~\cite{Saberi:2021weg}; with interactions, the conjecture has remained open.

		Our results are the following, see also \cref{fig:square}. First, we construct a \emph{derived} double copy $\DCh$, which is manifestly local and commutes with twisting. Second, we show that $\DCh$ maps ten-dimensional SYM theory to type IIB supergravity together with additional Ramond--Ramond (RR) zero modes, which to our knowledge have not been noted in this context before. Third, after twisting, we obtain the double copy of hCS theory to \emph{full} BCOV theory, and the RR zero modes explain by which fields the latter exceeds the minimal theory. As a corollary, we obtain a proof of the Costello--Li conjecture for all holomorphic supercharges that twist both factors of the double copy, see \cref{obs:CL}.

		Here, `derived' is meant in the sense of homotopical algebra. That is, constraints are imposed only \emph{up to homotopy}, i.e.~up to terms that are exact with respect to the BRST differential, at the price of corrections at higher orders, as done for the kernel of the divergence operator in BCOV theory in~\cite{Costello:2012cy}. Because the twists of supersymmetric gauge theories are well understood and many supergravities are double copies~\cite{Borsten:2013bp,Anastasiou:2013hba,Anastasiou:2015vba,Anastasiou:2016csv,Anastasiou:2017nsz,Bern:2019prr}, this is a systematic approach to twisted supergravity.

		\paragraph{Local homotopy algebras.}
		A perturbative classical field theory is encoded in a homotopy algebra, namely an $L_\infty$-algebra $\frL$ (i.e.~a generalization of a Lie algebra with brackets of any number of arguments), whose elements are the ghosts, fields, and antifields, and whose brackets $\mu_n$ encode the BV action~\cite{Zwiebach:1992ie,Hohm:2017pnh,Jurco:2018sby,Jurco:2019bvp}. The field equations are the Maurer--Cartan equation
		\begin{equation}\label{eq:MC}
			\mu_1(\Phi)+\tfrac12\mu_2(\Phi,\Phi)+\tfrac{1}{3!}\mu_3(\Phi,\Phi,\Phi)+\cdots\ =\ 0~.
		\end{equation}
		Equivalences of field theories are quasi-isomorphisms (essentially field redefinitions plus integrating out auxiliary fields, see the End Matter), and tree-level amplitudes are given by the equivalent $L_\infty$-algebra on the on-shell states~\cite{Jurco:2018sby,Macrelli:2019afx,Jurco:2020yyu,Saemann:2020oyz,JalaliFarahani:2023sfq,Bonezzi:2023xhn,Alfonsi:2024utl}, see also~\cite{Doubek:2017naz,Jurco:2019yfd,Jurco:2401.06110,Jurco:2026hjx} for the quantum case.

		This picture, however, ignores locality, and so do the standard tools of homotopy algebra: passing to the on-shell states involves propagators, and turning identities that hold up to homotopy into exact ones usually involves products of fields at separate points. We therefore adapt these tools and only admit operations and maps that are, including all higher corrections, \emph{local}, i.e.~given by differential operators~\cite{Costello:2021jvx}, and translation-invariant.

		For gauge theories, one can strip off the gauge algebra $\frg$, $\frL=\frg\otimes\frC$, where $\frC$ is a local $C_\infty$-algebra (i.e.~a graded-commutative algebra that is associative up to homotopy). Its differential $\sfd$ encodes the linearized gauge transformations and field equations, its product the cubic vertices, and its higher products the vertices of higher order~\cite{Zeitlin:2008cc,Borsten:2021hua,Bonezzi:2022yuh,Bonezzi:2024fhd,Bonezzi:2025bgv}. For SYM theory in ten dimensions, $\frC$ is spanned by the ghost $c$, the gluon $A$, the gluino $\psi$, and their antifields.

		Let us first consider theories in which all vertices are cubic. Then there are no higher products, and $\frC$ is simply a differential graded commutative algebra, whose product is associative. Colour--kinematics duality~\cite{Bern:2008qj,Bern:2010ue} is captured by an additional operator $\sfb$ of degree~$-1$ and second order (i.e.~acting on products like a second-order differential operator~\cite{koszul1985crochet}) with
		\begin{equation}\label{eq:box}
			[\sfd,\sfb]\ =\ \wave\eand\sfb^2\ =\ 0~,
		\end{equation}
		so that $\sfb/\wave$ is a propagator with numerator $\sfb$. The derived bracket of $\sfb$,
		\begin{equation}\label{eq:derived}
			\{x,y\}\ \coloneqq\ \sfb(xy)-\sfb(x)y-(-1)^{|x|}x\,\sfb(y)~,
		\end{equation}
		where $|x|$ is the total parity (i.e.~the degree, which is one minus the ghost number, plus the fermion number), is the Lie bracket of the kinematic Lie algebra~\cite{Monteiro:2011pc,Reiterer:2019dys}. One calls $(\frC,\sfd,\sfb)$ a $\BVb$-algebra~\cite{Reiterer:2019dys,Borsten:2022vtg,Borsten:2022ouu,Borsten:2023reb,Borsten:2023ned,Borsten:2023paw,Borsten:2024cfx,Bonezzi:2022bse}, see also~\cite{Borsten:2021gyl,Bonezzi:2023pox,Bonezzi:2023ciu,Ben-Shahar:2024dju,Armstrong-Williams:2024icu,Diaz-Jaramillo:2025gxw,Bonezzi:2026qxf,Bonezzi:2026lih,Borsten:2026rfz}.

		Let us briefly recall why this structure implies colour--kinematics duality, cf.~\cite{Reiterer:2019dys,Borsten:2022vtg,Borsten:2023reb,Borsten:2023ned}. For external states with $\sfb(\phi_i)=0$, which is a generalized Lorenz gauge for $\sfb$ as in~\eqref{eq:b} below, $\{\phi_1,\phi_2\}=\sfb(\phi_1\phi_2)$ is a cubic vertex followed by the numerator of a propagator. Iterating this, we obtain the tree-level currents
		\begin{equation}\label{eq:currents}
			J_{1\ldots n}\ =\ \sum_\Gamma\frac{c_\Gamma\,n_\Gamma}{\prod_{e\in\Gamma}s_e}~,
		\end{equation}
		up to signs, where the sum is over cubic trees $\Gamma$ with propagators $1/s_e$. The colour factors $c_\Gamma$ are nested commutators in $\frg$, and the numerators $n_\Gamma$ are the same nested expressions in the kinematic bracket, e.g.~$\{\{\phi_1,\phi_2\},\phi_3\}$, so that both obey the same Jacobi identities. Locality is crucial here: because $\sfb$ and the product are local, the $n_\Gamma$ are polynomials in the momenta, and all poles are those of the propagators.

		On the component fields of SYM theory, we can take
		\begin{equation}\label{eq:b}
			\begin{gathered}
				\sfb(A)\ =\ \partial^\mu A_\mu~,~~~\sfb(A^+)_\mu\ =\ A^+_\mu~,\\
				\sfb(c^+)_\mu\ =\ \partial_\mu c^+~,~~~\sfb(\psi^+)\ =\ \gamma^\mu\partial_\mu\psi^+~,
			\end{gathered}
		\end{equation}
		and $\sfb(c)=\sfb(\psi)=0$. However, SYM theory also has a quartic vertex, so that the product on $\frC$ is associative only up to homotopy. Moreover, $\sfb^2\neq0$, and also the Jacobi identity for~\eqref{eq:derived} holds only up to homotopy. That is, SYM theory carries a $\BVb$-algebra \emph{up to homotopy} (i.e.~up to corrections controlled by higher operations), or $\BVb_\infty$-algebra, a notion introduced in~\cite{Reiterer:2019dys} and realized there for four-dimensional Yang--Mills theory, see also~\cite{Medina-Mardones:2512.12948}.

		All the observations below are proved in the companion paper~\cite{Borsten:2026aa}, with sketches in the End Matter.
		\begin{observation}\label{obs:kin}
			Ten-dimensional SYM theory has an off-shell kinematic Lie algebra up to homotopy (technically, SYM theory carries a $\BVb_\infty$-algebra), given by local, translation-invariant operations on the component fields. For fixed $\frC$, this structure, including the choice of $\sfb$, is unique up to equivalence.
		\end{observation}
		The essential condition is the Fierz identity $\gamma_{\mu(\alpha\beta}\gamma^\mu_{\gamma)\delta}=0$, which holds for chiral spinors, but fails if both chiralities are present. As a structure up to homotopy suffices, this derives tree-level colour--kinematics duality from the component action, complementing the pure spinor derivations~\cite{Ben-Shahar:2021doh,Borsten:2023reb}.

		For the double copy, we would like to have a \emph{cubic formulation} of the theory, i.e.~an equivalent algebra $\frA$ in which all interaction vertices are cubic and the kinematic Jacobi identity holds exactly. As in the familiar cubic formulations of Yang--Mills theory~\cite{Okubo:1979gt,Bern:2010yg}, this requires auxiliary fields. The general construction, known as rectification in mathematics~\cite{Loday:2012aa,Medina-Mardones:2512.12948}, involves products of fields at \emph{independent} points, so that the result is not a local field theory. We can, however, remain \emph{local} by placing all fields at the same point, but keeping their derivatives, see the End Matter. The elements of $\frA$ are then infinite towers of ordinary tensor fields on space-time, all operations are local, and the tree-level amplitudes are unchanged, so that~\eqref{eq:currents} applies. Merely the relation $\sfb^2=0$ still receives corrections: $\sfd$ and $\sfb$ are now the lowest orders of a differential
		\begin{equation}\label{eq:almoststrict}
			\frD(t)\ \coloneqq\ \sfd+t\,\sfb+\sum_{k\geq2}t^k\sfe_k\ewith\frD(t)^2\ =\ t\,\wave~,
		\end{equation}
		where $t$ is a formal parameter of degree~$2$. This will not affect our discussion, but it is one of the obstacles to extending it to loop level, see the Outlook.

		\paragraph{Derived double copy.}
		Consider the tensor product $\frA\otimes\tilde\frA$ of two such algebras, and restrict it to the subspace $\frB$ on which $\partial_\mu\otimes{\sfid}={\sfid}\otimes\partial_\mu$, where $\sfid$ is the identity map. This identification of the left and right space-times ensures that we obtain an ordinary field theory rather than a double field theory, cf.~\cite{Hull:2009mi,Hohm:2011dz,Diaz-Jaramillo:2021wtl,Bonezzi:2022yuh,Bonezzi:2023ced,Bonezzi:2023ciu,Borsten:2023ned}. On $\frB$, the operators
		\begin{equation}\label{eq:bminus}
			\hat\sfd\ \coloneqq\ \sfd\otimes{\sfid}+{\sfid}\otimes\tilde\sfd\eand\sfb^-\ \coloneqq\ \sfb\otimes{\sfid}-{\sfid}\otimes\tilde\sfb
		\end{equation}
		anticommute, as $[\hat\sfd,\sfb^-]={\wave}\otimes{\sfid}-{\sfid}\otimes{\wave}=0$. In previous work, a double copy was constructed from the kernel of $\sfb^-$~\cite{Bonezzi:2022bse,Borsten:2023ned,Borsten:2023paw}, see also~\cite{Anastasiou:2014qba,Anastasiou:2018rdx,Luna:2020adi,Borsten:2020xbt,Borsten:2020zgj,Borsten:2021hua} for related constructions. This has two shortcomings. First, taking a kernel is not compatible with equivalences in general, so that equivalent gauge theories may have inequivalent double copies, even if their amplitudes agree. Second, solving the constraint $\sfb^-\Phi=0$ generally leads to non-local expressions. The latter problem is familiar from Kodaira--Spencer theory\footnote{Older literature does not always distinguish between Kodaira--Spencer theory and minimal or full BCOV theory; we follow~\cite{Costello:2016mgj}.}, whose fields are polyvector fields subject to $\partial\alpha=0$, and whose kinetic term contains $\partial^{-1}$~\cite{Bershadsky:1993cx}. Costello and Li instead impose the constraint up to homotopy, which leads to the local BCOV theory~\cite{Costello:2012cy}. We proceed in the same way and define the \emph{derived double copy}
		\begin{equation}\label{eq:DCh}
			\begin{aligned}
				\DCh(\frA,\tilde\frA)\ &\coloneqq\ \big(\frB[[t]]\,,\ \hat\frD(t)\,,\ \{-,-\}_-\big)~,\\
				\hat\frD(t)\ &\coloneqq\ \frD(t)\otimes{\sfid}+{\sfid}\otimes\tilde\frD(-t)~,
			\end{aligned}
		\end{equation}
		where $\{-,-\}_-$ is the derived bracket of $\sfb^-$. By~\eqref{eq:almoststrict}, $\hat\frD(t)=\hat\sfd+t\,\sfb^-+\cdots$, where the terms of higher order in $t$ compensate for $\sfb^2\neq0$. For $\sfb^2=0$, the original double copy $\ker\sfb^-$ is contained in $\DCh$ as the fields without higher orders in $t$, for which the constraint $\sfb^-\Phi=0$ holds exactly. In general, however, this constraint is relaxed. In linearized BCOV theory, for example, the constraint $\partial\alpha=0$ is replaced by the equations $\partial\alpha_0+\dbar\alpha_1=0$, $\partial\alpha_1+\dbar\alpha_2=0$, etc., for a tower of fields $\alpha=\alpha_0+t\,\alpha_1+\cdots$. That is, $\partial\alpha_0$ need not vanish but only has to be $\dbar$-exact.

		There is also a stringy reason for~\eqref{eq:DCh}. The operator $\sfb^-$ corresponds to the ghost mode $b_0^-$, whose BRST variation $L_0^-$ generates the rotations of the closed string worldsheet. Imposing the constraint $b_0^-=0$ homotopically amounts to passing to $\sfU(1)$-equivariant cohomology (i.e.~to states modulo rotations), and $t$ is the equivariant parameter, precisely as for the closed string states of the B-model~\cite{Costello:2019jsy}.

		\begin{observation}\label{obs:inv}
			We call two gauge theories \emph{locally equivalent} if their algebras $\frA$ are related by a local, translation-invariant equivalence, and analogously for their double copies. The derived double copy~\eqref{eq:DCh} of two local gauge theories is again a local theory, with at most cubic interaction vertices. Locally equivalent gauge theories have locally equivalent derived double copies.
		\end{observation}
		(Here and below, a theory is given by its field equations and gauge symmetries; we do not discuss cyclic structures, which encode the action.) Explicitly, the field equations read as $\hat\frD(t)\Phi+\tfrac12\{\Phi,\Phi\}_-=0$, and the price for this simple form is an infinite number of auxiliary fields. The derived double copy is thus essentially independent of the gauge-fixing data, such as the choice of $\sfb$, and of local, translation-invariant reformulations of the gauge theories that are compatible with $\sfb$ up to homotopy. Restricting to translation-invariant equivalences is natural, because translations enter the definition of $\frB$, and also necessary, as there are counterexamples otherwise~\cite{Borsten:2026aa}. For other approaches to off-shell double copies, see~\cite{Borsten:2020xbt,Bonezzi:2022bse,Bonezzi:2023lkx,Bonezzi:2025anl,Bonezzi:2025bvl,Ben-Shahar:2025dci}, and for Kodaira--Spencer theory as a double copy,~\cite{Bonezzi:2024dlv,Ben-Shahar:2025dci,Hohm:2026sff}.

		\paragraph{Double copy commutes with twisting.}
		Let $\chi$ be a constant, commuting spinor, regarded as an element of $\frC$ in the position of the gluino. The products $\chi\cdot A=\gamma^\mu\chi A_\mu\in\psi^+$ and $(\chi\cdot\psi)_\mu=\chi\gamma_\mu\psi\in A^+$ are given by the cubic vertices, and together with~\eqref{eq:b}, the derived bracket~\eqref{eq:derived} reproduces~\eqref{eq:susy}. The same holds for the antifields. Moreover, $\sfd\chi=0$, and
		\begin{equation}\label{eq:pure}
			\{\chi,\chi\}_\mu\ =\ \chi\gamma_\mu\chi
		\end{equation}
		vanishes precisely if $\chi$ is a pure spinor. The supercharges $Q=\{\chi,-\}$ of the holomorphic twist, which are nilpotent up to homotopy, are thus given by Maurer--Cartan elements (i.e.~solutions to~\eqref{eq:MC}) of the kinematic algebra. In the language of homotopy algebras, Witten twisting and supergravity twisting are then both twists by Maurer--Cartan elements~\cite{Kraft:2022efy,Borsten:2025hrn,Borsten:2025dyv}.

		In SYM theory, $\chi$ is not the VEV of a field: it carries no colour, and one has to adjoin a global ghost to describe the twist as a background~\cite{Borsten:2025hrn}. The double copy, however, replaces the colour Lie algebra by a second kinematic algebra. The latter contains the constant ghost~$1$, which is the unit of the product, and we can form
		\begin{equation}\label{eq:VEV}
			\Phi_Q\ =\ a\,\chi\otimes1-\tilde a\,1\otimes\tilde\chi~,~~~a,\tilde a\in\IC~.
		\end{equation}
		Since products of a gluino and a ghost are the ghosts of local supersymmetry, $\Phi_Q$ is a constant VEV for the bosonic ghost of supergravity. At leading order, it is a Maurer--Cartan element, and
		\begin{equation}\label{eq:adPhi}
			\{\Phi_Q,-\}_-\ =\ a\,Q\otimes{\sfid}+{\sfid}\otimes\tilde a\,\tilde Q~.
		\end{equation}
		Hence, the Witten twists of the two factors combine into a supergravity twist. To make this precise, we have to include all higher corrections, see the End Matter. We call a supercharge $Q$ \emph{compatible} with a kinematic algebra if it preserves the latter up to homotopy. It then also induces a twist $\frA_Q$ of the cubic formulation $\frA$.

		\begin{observation}\label{obs:twist}
			Twisting commutes with the derived double copy: for supercharges $Q$ and $\tilde Q$ that are compatible with the kinematic algebras of two gauge theories,
			\begin{equation}\label{eq:commute}
				\DCh(\frA_Q,\tilde\frA_{\tilde Q})\ =\ \DCh(\frA,\tilde\frA)_{Q\otimes{\sfid}+{\sfid}\otimes\tilde Q}~.
			\end{equation}
			The supercharges of ten-dimensional SYM theory given by pure spinors are compatible, and their extension is unique up to equivalence. If both factors are twisted by non-zero multiples of the supercharge for the same pure spinor, then~\eqref{eq:commute} is equivalent to full BCOV theory on $\IC^5$.
		\end{observation}
		Here, full BCOV theory is given by the differential graded Lie algebra
		\begin{equation}\label{eq:BCOV}
			\big(\PV^{\bullet,\bullet}(\IC^5)[[t]]\,,\ \dbar+t\,\partial\,,\ \{-,-\}\big)~,
		\end{equation}
		where $\PV^{i,j}$ are the polyvector fields (i.e.~antisymmetrized products of holomorphic vector fields) of degree $i$ with values in $(0,j)$-forms, $\partial$ is the divergence, and the bracket extends the Lie bracket of vector fields. For hCS theory, no higher corrections are needed, and the $\BVb$-algebra is given by the $(0,j)$-forms with differential $\dbar$~\cite{Borsten:2022vtg}, $\sfb^-$ becomes the divergence, and the equivariant parameter $t$ becomes the formal variable of~\cite{Costello:2012cy}. The kernel of $\sfb^-$ would only have produced Kodaira--Spencer theory.

		\paragraph{Type IIB supergravity and Ramond--Ramond zero modes.}
		The untwisted derived double copy of ten-dimensional SYM theory is type IIB supergravity plus the zero modes
		\begin{equation}\label{eq:zeromodes}
			t^k\,e\ewith e\ =\ \psi\,\tilde\psi^+-\psi^+\,\tilde\psi~,~~~k\geq0~,
		\end{equation}
		where the spinor indices are contracted and the coefficients are constant. They exist at zero momentum only and are invisible to amplitudes with generic momenta.

		These zero modes are natural from the perspective of string theory. The double copy originates from the Kawai--Lewellen--Tye (KLT) relations~\cite{Kawai:1985xq}, and off shell, one should compare with string field theory. For closed strings, Sen's formulation~\cite{Sen:2015uaa,Sen:2015nph} contains a second string field, which is free and decouples, cf.~also~\cite{Rist:2020uaa}. In the massless RR sector, one obtains a democratic version of Sen's mechanism~\cite{Mamade:2025jbs} (i.e.~one treating RR fields and their duals on equal footing), with additional fields for \emph{all} RR field strengths and not merely for~$F_5$. At the free level, we find the same structure in the derived double copy, where the additional fields contain the RR potentials $C_0,C_2,\ldots,C_8$. Decoupling them fails for constant modes, and the $t^k e$ are left behind. At zero momentum, $e$ matches a class known from string field theory~\cite{Berkovits:1997mc}, and we expect the $t^k e$ with $k\geq1$ to correspond to further superghost zero modes. In particular, $e$ is the antifield of a constant ten-form, i.e.~the tadpole of space-filling branes.

		\begin{observation}\label{obs:IIB}
			The zero modes~\eqref{eq:zeromodes} can be removed from the derived double copy of ten-dimensional SYM theory consistently with the interactions, and the result is equivalent to classical type IIB supergravity with RR field strengths, to all orders in the fields. At the free level, the derived double copy is equivalent to the direct sum of this supergravity theory and the zero modes.
		\end{observation}
		Here, RR field strengths means that $F_1$, $F_3$, and the self-dual $F_5$ are fundamental fields subject to Bianchi identities, and there are no RR potentials. By type IIB supergravity we mean the consistent completion of the formulas of~\cite{Bergshoeff:2001pv} by covariant local terms of the same scaling weight and of higher order in the fermions, with unchanged bosonic gauge transformations. This completion exists and is unique~\cite{Borsten:2026aa}, and these formulas are our only physical input. The equivalences are given by translation-invariant maps. For the statement about interactions, we use that both sides have the same tree-level amplitudes, given by the KLT relations for all multiplicities, and that the remaining cubic interactions at zero momentum can be excluded.

		\paragraph{The Costello--Li conjecture.}
		Under the twist by~\eqref{eq:VEV} with $a\tilde a\neq0$, the zero modes $t^k e$ are mapped to non-zero multiples of $t^k\,\partial_1\wedge\cdots\wedge\partial_5$. These span the cohomology by which full BCOV theory exceeds the minimal theory, whose fields are the $t^k\PV^{i,\bullet}$ with $i+k\leq4$. The latter are not closed under the bracket in~\eqref{eq:BCOV}. In an equivalent form of full BCOV theory, however, all interactions take values in the image of $\partial$~\cite{Costello:2015xsa}, and minimal BCOV theory is its restriction to these fields. It is equivalent to $\partial\PV$ with differential $\dbar$ and bracket $\partial(\alpha\wedge\beta)$.

		\begin{observation}\label{obs:CL}
			Let $\chi$ be a pure spinor and $a\tilde a\neq0$. The twist of type IIB supergravity with RR field strengths by the constant ghost $\chi\otimes(a,\tilde a)$ is equivalent to minimal BCOV theory on $\IC^5$. If the RR zero modes~\eqref{eq:zeromodes} are included, one obtains full BCOV theory instead.
		\end{observation}
		This holds to all orders in the fields, as an equivalence of classical local $L_\infty$-algebras. (This theory comes with a degenerate BV pairing, which we ignore here.)

		In \cref{obs:CL}, $(a,\tilde a)$ refers to the two factors of the double copy, i.e.~to the left- and right-moving sectors of the fundamental string. The cases $\tilde a=a$ and $\tilde a=\rmi a$ represent the two orbits of holomorphic supercharges found in~\cite{Hahner:2025wnf}, and both yield minimal BCOV theory. In~\cite{Costello:2016mgj}, one twists by $(Q,0)$, i.e.~by a supercharge in one of the two copies of the spinor bundle. Read in our basis, this is the excluded case $a\tilde a=0$, in which only one copy of SYM theory is twisted, see the End Matter. The basis in~\cite{Costello:2016mgj} is, however, later fixed by the central charge of a string. If this is the fundamental string, then $\tilde a=\pm a$, and the conjecture is a special case of \cref{obs:CL}.

		\Cref{obs:CL} also clarifies the origin of the additional fields of full BCOV theory. These were expected to arise from closed string states outside of supergravity~\cite{Costello:2016mgj}, and more specifically, from massive string modes~\cite{Hahner:2026mfg,Hahner:2026xpf}. We find that they are not massive modes, but descend from RR zero modes, which are present in the double copy of SYM theory, where there are no massive modes. Conversely, linearized massive modes disappear under the twist: since the anti-holomorphic derivatives are $Q$-exact in the twisted theory, so is $\wave$, and on a field of mass $m\neq0$, the identity $m^{-2}\wave$ is $Q$-exact on shell.

		\paragraph{Outlook.}
		Our construction is general: in arbitrary dimensions, it yields the twists of supergravities that are double copies, provided that the supersymmetric gauge theory factors carry $\BVb_\infty$-algebras to which their supercharges extend. Here, we verified the latter for ten-dimensional SYM theory. More generally, the combination of locality and invariance under field redefinitions suggests that the derived double copy is a good starting point for formalizing and proving the double copy itself, and this is work in progress. Extending our results to loop level will require compatibility with the BV pairing and an algebra with $\sfb^2=0$, cf.~\cite{Borsten:2021gyl,Borsten:2023ned}. Finally, Witten twisting is closely related to supersymmetric localization~\cite{Witten:1988ze,Pestun:2007rz,Borsten:2025dyv}. Since the double copy maps Witten twists to supergravity twists, this may be useful for localization in supergravity~\cite{Dabholkar:2010uh,deWit:2018dix,Jeon:2018kec}.

		\begin{endmatter}

			We sketch the proofs of our results; for details, see~\cite{Borsten:2026aa}.

			\paragraph{Equivalences.}
			A morphism of $L_\infty$-algebras $\phi\colon\frL\rightarrow\frL'$ consists of a chain map $\phi_1$ and multilinear maps $\phi_n$ of $n\geq2$ arguments. It describes the field redefinition
			\begin{equation}\label{eq:morphism}
				\Phi\ \mapsto\ \phi_1(\Phi)+\tfrac12\phi_2(\Phi,\Phi)+\tfrac{1}{3!}\phi_3(\Phi,\Phi,\Phi)+\cdots~,
			\end{equation}
			which maps solutions of~\eqref{eq:MC} to solutions and gauge orbits to gauge orbits. It is a \emph{quasi-isomorphism} if $\phi_1$ induces an isomorphism on the cohomology of $\mu_1$, i.e.~essentially on the solutions of the linearized field equations modulo gauge transformations. Note that $\phi_1$ itself need not be invertible: an auxiliary field with an algebraic field equation, for example, does not contribute to the cohomology, and it can be added or integrated out. Quasi-isomorphic theories have the same tree-level amplitudes. Any quasi-isomorphism has a quasi-inverse, but the latter is generally non-local, as in the passage to the on-shell states. For a \emph{local, translation-invariant equivalence}, we therefore require more: there is a morphism $\phi'\colon\frL'\rightarrow\frL$ such that $\phi'\circ\phi$ and $\phi\circ\phi'$ are the identity up to homotopy, e.g.~$\phi'_1\circ\phi_1=\sfid+\mu_1\circ h+h\circ\mu_1$, and all these maps, including the homotopies, are given by differential operators with constant coefficients. The same notions apply to $C_\infty$- and $\BVb_\infty$-algebras, for which the maps have to be compatible with all operations, and in particular with $\sfb$, up to homotopy.

			\paragraph{\Cref{obs:kin}.}
			A $\BVb_\infty$-structure is a solution $\delta=\sfd+\sfb+\mathsf{m}_2+\cdots$ of a Maurer--Cartan equation in the local coderivations of the cofree Gerstenhaber coalgebra on the fields~\cite{Reiterer:2019dys}. We solve it order by order in the arity $n$. The obstruction at each step is a class in the cohomology of the translation-invariant $n$-ary polydifferential operators. This cohomology vanishes below degree $2-n$, as follows from estimates for the depth of the modules of on-shell fields over the ring of momenta. The remaining obstructions, in degree $2-n$, are those to the homotopy Jacobi identity. By scaling, they contain $5-n$ derivatives at most, which excludes $n\geq6$; for $n=5$, gauge invariance would require at least five derivatives. For $n=3,4$, one verifies explicitly that they are exact, using the chiral Fierz identity for the part with four spinors. Two solutions with the same $\frC$ differ by classes in degrees below $2-n$. These vanish, and the solutions are therefore equivalent.

			\paragraph{Local cubic formulation.}
			Mathematically, passing to the cubic formulation is a rectification, usually by the bar--cobar construction.
			The elements of the latter are words $\phi_1\otimes\cdots\otimes\phi_N$ in the fields. We replace them by \emph{multi-jets}, families of ordinary tensor fields $\Phi_{\alpha_1\ldots\alpha_N}(x)$ labelled by multi-indices $\alpha_i$ and subject to the Leibniz rule
			\begin{equation}\label{eq:multijet}
				\partial_\mu\Phi_{\alpha_1\ldots\alpha_N}\ =\ \sum_{i=1}^N\Phi_{\alpha_1\ldots(\alpha_i+\mu)\ldots\alpha_N}~,
			\end{equation}
			where $\alpha_i+\mu$ contains one more derivative in the direction~$\mu$. The basic example is $\partial^{\alpha_1}\phi_1(x)\cdots\partial^{\alpha_N}\phi_N(x)$.
			The local cubic formulation $\frA$ carries local operators $\sfd$, $\sfb$, and $\sfe_k$, $k\geq2$, which satisfy~\eqref{eq:almoststrict}. Here, $\sfd$ and $\sfe_k$ are derivations, and $\sfb$ is of second order. In components, this reads as $\sfd^2=0$, $[\sfd,\sfb]=\wave$, $\sfb^2=-[\sfd,\sfe_2]$, etc. Since $\sfb^2$ is a derivation, the derived bracket~\eqref{eq:derived} still satisfies the Jacobi identity exactly.
			\begin{observation}\label{obs:rect}
				Let $\frC$ be a $\BVb_\infty$-algebra with polydifferential structure maps with constant coefficients. The words in $\frC$ with multi-jets as entries form an algebra $\frA$ with pointwise product and differential operators satisfying~\eqref{eq:almoststrict}. There is a translation-invariant contraction of $\frA$ onto $\frC$, given by differential operators, which maps the product on $\frA$ to that on $\frC$.
			\end{observation}
			On words, the cobar construction of~\cite{Reiterer:2019dys} yields operators that satisfy~\eqref{eq:almoststrict}, and the Koszulness of the Gerstenhaber operad~\cite{Getzler:1994pn} yields the contraction. All these operators are composed of permutations and polydifferential operators with constant coefficients acting on the letters of a word. By the Leibniz rule, the latter also act on multi-jets, and all identities, being identities between polynomials in the momenta, carry over. This includes the contraction, so that the infinitely many auxiliary fields do not contribute to the cohomology. On each component field, all operators are of finite order in the derivatives.

			The same construction applies to other homotopy algebras. For $L_\infty$-algebras, it shows that any classical field theory with polynomial interactions and constant coefficients is \emph{locally} equivalent to one with field equation $\sfd\Phi+\tfrac12[\Phi,\Phi]=0$, in which the bracket is pointwise and all derivatives have been moved to $\sfd$. For colour-stripped SYM theory, jets of finite order suffice. This is no longer possible once $\sfb$ is included because the kinematic bracket contains derivatives, just as the Lie bracket of vector fields does. Any given amplitude or vertex, however, only involves finitely many derivatives.

			\paragraph{\Cref{obs:inv}.}
			On $\frB$, the differential in~\eqref{eq:DCh} satisfies $\hat\frD(t)^2=t\,({\wave}\otimes{\sfid}-{\sfid}\otimes{\wave})=0$. All terms in $\hat\frD(t)$ except for $\sfb^-$ are derivations of the product, so that $t\,\{-,-\}_-$ measures the failure of $\hat\frD(t)$ to be a derivation. Together with $\hat\frD(t)^2=0$, this implies that $\hat\frD(t)$ is a derivation of the bracket, and the Jacobi identity follows as $\sfb^-$ is of second order and $(\sfb^-)^2$ is a derivation. For the invariance, consider local, translation-invariant equivalences $\phi$ and $\tilde\phi$ of the cubic formulations of both factors. They are compatible with the product, the bracket, and $\frD(t)$, so that $\phi\otimes\tilde\phi$, with $t$ replaced by $-t$ in $\tilde\phi$, is a morphism between the derived double copies. At lowest order in $t$, the inverse and the homotopies are composed of those of $\phi$ and $\tilde\phi$, and they restrict to $\frB$ because they are translation-invariant. The higher orders in $t$ and in the fields follow by homological perturbation theory, and each order only involves finitely many compositions of local maps. The derived double copies are therefore again locally equivalent.

			\paragraph{\Cref{obs:twist}.}
			Technically, a supercharge $Q$ is compatible if the $\BVb_\infty$-structure $\delta$ can be deformed to $\delta+q$, where $q$ starts with $Q$. The local cubic formulation $\frA_Q$ of $\delta+q$ has the same product and bracket as that of $\delta$, and only $\frD(t)$ changes to $\frD(t)+\caQ(t)$, where $\caQ(t)$ is an odd derivation of product and bracket with $(\frD(t)+\caQ(t))^2=t\,\wave$. Hence, twisting both factors merely adds $\caQ(t)\otimes{\sfid}+{\sfid}\otimes\tilde\caQ(-t)$ to the differential of the derived double copy, and this is~\eqref{eq:commute}. For SYM theory, $q$ is a power series in $\chi$ that starts with~\eqref{eq:susy}. It also contains the non-linear term in the variation of the gluino, which is the homotopy that corrects $\{\chi,-\}$ to a derivation of the product of $\frC$. Higher brackets with only $\chi$ as arguments vanish by degree and fermion parity. The obstruction theory is that of \cref{obs:kin}, and the only non-trivial obstructions are the invariance of the action under supersymmetry and the nilpotency of $Q$ up to homotopy for pure spinors. The twisted SYM theory is related to the Dolbeault algebra of $\IC^5$ by a homotopy equivalence as in \cref{obs:inv}. In suitable coordinates on the tensor product of two Dolbeault algebras, $\hat\sfd=\dbar$ and $\sfb^-=\partial$, which yields~\eqref{eq:BCOV} with the Schouten--Nijenhuis bracket. The equivalence only preserves the grading by parity.

			\paragraph{\Cref{obs:IIB}.}
			The zero modes arise as follows. Let $S$ be the ring of polynomials in the momenta $p$ and $R=S/(p^2)$. At the free level, $\DCh$ differs from the product of the on-shell fields by $\mathsf{Tor}^R_i$, $i\geq1$, of the modules of on-shell spinors, which are periodic in $i$ with period two~\cite{Eisenbud:1980} and supported at $p=0$. They contribute one class in every second degree, the $t^k e$. With interactions, the $L_\infty$-isomorphism $x\mapsto[t(\rme^{x/t}-1)]_{\geq0}$, which is known from BCOV theory~\cite{Costello:2015xsa}, brings the brackets of $\DCh$ to a form in which they factor through the additional fields in $t^{-1}\frB[t^{-1}]$. These contain the constant modes $z_j=[t^{-j}e]$, $j\geq1$. The differential and all brackets vanish identically on the $z_j$, and not merely in cohomology, so that they span a central ideal. Dividing by the latter defines $\frI^\flat$, whose cohomology embeds into that of the derived double copy with the $t^k e$ as cokernel. To identify $\frI^\flat$, we compare tree-level amplitudes. Those of the double copy take the KLT form at any multiplicity because the numerators with $\sfb$ applied at the root are nested derived brackets. On the supergravity side, supersymmetry fixes the three-point amplitudes up to a constant, and inductively, the difference of the $n$-point amplitudes has no poles. If two of the external states are gravitons, it has too few derivatives to be gauge invariant, and therefore vanishes. By supersymmetry, it then vanishes for all external states. To pass from the amplitudes back to the field theories, we use a \emph{reconstruction theorem}~\cite{Borsten:2026aa}: two local, translation-invariant $L_\infty$-algebras with the same free fields and the same tree-level amplitudes at generic momenta agree up to local field redefinitions and classes in cohomology groups of local interactions that are supported at zero momentum. That is, once the amplitudes have been matched, it only remains to compare these classes. For type IIB supergravity with all RR potentials, these groups vanish for quartic and higher interactions, and the cubic classes that are invariant under Lorentz transformations and the fermion parities of both factors are given by the Noether charges for rotations of the doublets, such as $(\phi,C_0)$ and $(B,C_2)$. They are excluded by consistency of the four-point amplitudes and the fact that the RR ghosts are central.

			\paragraph{\Cref{obs:CL}.}
			The equivalence of \cref{obs:IIB} is transported along the twist by $\Phi_Q$ in~\eqref{eq:VEV}. To this end, we use the democratic formulation with all RR potentials, in which the supersymmetries on both sides correspond to each other up to inner derivations. The twist then descends to the formulation with RR field strengths. The potential obstructions stem from the constant modes $z_j$; they reduce to a single number, the weight with which the constant axion $z_1$ acts by rescaling, and the latter vanishes. For $a\tilde a\neq0$, the twist of $\frI^\flat$ is minimal BCOV theory: in the twisted theory, the brackets factor through $(\partial\PV,\dbar)$ with bracket $\partial(\alpha\wedge\beta)$, which is $L_\infty$-quasi-isomorphic to the latter. This also holds for sheaves of $L_\infty$-algebras on $\IC^5$.

			For the twist by $(Q,0)$, i.e.~for $a\tilde a=0$, it is argued in~\cite{Costello:2016mgj} that the choice of supercharge is immaterial due to R-symmetry. The latter, however, rotates $(\phi,C_0)$ and $(B,C_2)$, and it does not act locally on RR field strengths. Indeed, the twist by $(Q,0)$ then differs from minimal BCOV theory by constant modes already at the free level. With the potentials $C_0$ and $C_2$, the R-symmetry acts locally. Assuming the standard $\sfSL(2,\IR)$-covariance of type IIB supergravity, the twist by $(Q,0)$ is then a version of minimal BCOV theory that also contains potentials~\cite{Borsten:2026aa}.

		\end{endmatter}

	\end{body}


\begin{thebibliography}{124}%
\makeatletter
\providecommand \@ifxundefined [1]{%
 \@ifx{#1\undefined}
}%
\providecommand \@ifnum [1]{%
 \ifnum #1\expandafter \@firstoftwo
 \else \expandafter \@secondoftwo
 \fi
}%
\providecommand \@ifx [1]{%
 \ifx #1\expandafter \@firstoftwo
 \else \expandafter \@secondoftwo
 \fi
}%
\providecommand \natexlab [1]{#1}%
\providecommand \enquote  [1]{``#1''}%
\providecommand \bibnamefont  [1]{#1}%
\providecommand \bibfnamefont [1]{#1}%
\providecommand \citenamefont [1]{#1}%
\providecommand \href@noop [0]{\@secondoftwo}%
\providecommand \href [0]{\begingroup \@sanitize@url \@href}%
\providecommand \@href[1]{\@@startlink{#1}\@@href}%
\providecommand \@@href[1]{\endgroup#1\@@endlink}%
\providecommand \@sanitize@url [0]{\catcode `\\12\catcode `\$12\catcode
  `\&12\catcode `\#12\catcode `\^12\catcode `\_12\catcode `\%12\relax}%
\providecommand \@@startlink[1]{}%
\providecommand \@@endlink[0]{}%
\providecommand \url  [0]{\begingroup\@sanitize@url \@url }%
\providecommand \@url [1]{\endgroup\@href {#1}{\urlprefix }}%
\providecommand \urlprefix  [0]{URL }%
\providecommand \Eprint [0]{\href }%
\providecommand \doibase [0]{https://doi.org/}%
\providecommand \selectlanguage [0]{\@gobble}%
\providecommand \bibinfo  [0]{\@secondoftwo}%
\providecommand \bibfield  [0]{\@secondoftwo}%
\providecommand \translation [1]{[#1]}%
\providecommand \BibitemOpen [0]{}%
\providecommand \bibitemStop [0]{}%
\providecommand \bibitemNoStop [0]{.\EOS\space}%
\providecommand \EOS [0]{\spacefactor3000\relax}%
\providecommand \BibitemShut  [1]{\csname bibitem#1\endcsname}%
\let\auto@bib@innerbib\@empty
\bibitem [{\citenamefont {Kawai}\ \emph {et~al.}(1986)\citenamefont {Kawai},
  \citenamefont {Lewellen},\ and\ \citenamefont {Tye}}]{Kawai:1985xq}%
  \BibitemOpen
  \bibfield  {author} {\bibinfo {author} {\bibfnamefont {H.}~\bibnamefont
  {Kawai}}, \bibinfo {author} {\bibfnamefont {D.~C.}\ \bibnamefont
  {Lewellen}},\ and\ \bibinfo {author} {\bibfnamefont {S.-H.~H.}\ \bibnamefont
  {Tye}},\ }\bibfield  {title} {\bibinfo {title} {{A relation between tree
  amplitudes of closed and open strings}},\ }\href
  {https://doi.org/10.1016/0550-3213(86)90362-7} {\bibfield  {journal}
  {\bibinfo  {journal} {Nucl. Phys. B}\ }\textbf {\bibinfo {volume} {269}},\
  \bibinfo {pages} {1} (\bibinfo {year} {1986})}\BibitemShut {NoStop}%
\bibitem [{\citenamefont {Bern}\ \emph {et~al.}(2008)\citenamefont {Bern},
  \citenamefont {Carrasco},\ and\ \citenamefont {Johansson}}]{Bern:2008qj}%
  \BibitemOpen
  \bibfield  {author} {\bibinfo {author} {\bibfnamefont {Z.}~\bibnamefont
  {Bern}}, \bibinfo {author} {\bibfnamefont {J.~J.~M.}\ \bibnamefont
  {Carrasco}},\ and\ \bibinfo {author} {\bibfnamefont {H.}~\bibnamefont
  {Johansson}},\ }\bibfield  {title} {\bibinfo {title} {{New relations for
  gauge-theory amplitudes}},\ }\href
  {https://doi.org/10.1103/PhysRevD.78.085011} {\bibfield  {journal} {\bibinfo
  {journal} {Phys. Rev. D}\ }\textbf {\bibinfo {volume} {78}},\ \bibinfo
  {pages} {085011} (\bibinfo {year} {2008})},\ \Eprint
  {https://arxiv.org/abs/0805.3993} {arXiv:0805.3993 [hep-ph]} \BibitemShut
  {NoStop}%
\bibitem [{\citenamefont {Bern}\ \emph
  {et~al.}(2010{\natexlab{a}})\citenamefont {Bern}, \citenamefont {Carrasco},\
  and\ \citenamefont {Johansson}}]{Bern:2010ue}%
  \BibitemOpen
  \bibfield  {author} {\bibinfo {author} {\bibfnamefont {Z.}~\bibnamefont
  {Bern}}, \bibinfo {author} {\bibfnamefont {J.~J.~M.}\ \bibnamefont
  {Carrasco}},\ and\ \bibinfo {author} {\bibfnamefont {H.}~\bibnamefont
  {Johansson}},\ }\bibfield  {title} {\bibinfo {title} {{Perturbative quantum
  gravity as a double copy of gauge theory}},\ }\href
  {https://doi.org/10.1103/PhysRevLett.105.061602} {\bibfield  {journal}
  {\bibinfo  {journal} {Phys. Rev. Lett.}\ }\textbf {\bibinfo {volume} {105}},\
  \bibinfo {pages} {061602} (\bibinfo {year} {2010}{\natexlab{a}})},\ \Eprint
  {https://arxiv.org/abs/1004.0476} {arXiv:1004.0476 [hep-th]} \BibitemShut
  {NoStop}%
\bibitem [{\citenamefont {Bern}\ \emph
  {et~al.}(2010{\natexlab{b}})\citenamefont {Bern}, \citenamefont {Dennen},
  \citenamefont {Huang},\ and\ \citenamefont {Kiermaier}}]{Bern:2010yg}%
  \BibitemOpen
  \bibfield  {author} {\bibinfo {author} {\bibfnamefont {Z.}~\bibnamefont
  {Bern}}, \bibinfo {author} {\bibfnamefont {T.}~\bibnamefont {Dennen}},
  \bibinfo {author} {\bibfnamefont {Y.-t.}\ \bibnamefont {Huang}},\ and\
  \bibinfo {author} {\bibfnamefont {M.}~\bibnamefont {Kiermaier}},\ }\bibfield
  {title} {\bibinfo {title} {{Gravity as the square of gauge theory}},\ }\href
  {https://doi.org/10.1103/PhysRevD.82.065003} {\bibfield  {journal} {\bibinfo
  {journal} {Phys. Rev. D}\ }\textbf {\bibinfo {volume} {82}},\ \bibinfo
  {pages} {065003} (\bibinfo {year} {2010}{\natexlab{b}})},\ \Eprint
  {https://arxiv.org/abs/1004.0693} {arXiv:1004.0693 [hep-th]} \BibitemShut
  {NoStop}%
\bibitem [{\citenamefont {Carrasco}(2015)}]{Carrasco:2015iwa}%
  \BibitemOpen
  \bibfield  {author} {\bibinfo {author} {\bibfnamefont {J.~J.~M.}\
  \bibnamefont {Carrasco}},\ }\bibfield  {title} {\bibinfo {title} {{Gauge and
  gravity amplitude relations}},\ }in\ \href
  {https://doi.org/10.1142/9789814678766_0011} {\emph {\bibinfo {booktitle}
  {{Theoretical Advanced Study Institute in Elementary Particle Physics:
  Journeys Through the Precision Frontier: Amplitudes for Colliders}}}},\
  \bibinfo {editor} {edited by\ \bibinfo {editor} {\bibfnamefont
  {L.}~\bibnamefont {Dixon}}\ and\ \bibinfo {editor} {\bibfnamefont
  {F.}~\bibnamefont {Petriello}}}\ (\bibinfo  {publisher} {World Scientific},\
  \bibinfo {year} {2015})\ pp.\ \bibinfo {pages} {477--557},\ \Eprint
  {https://arxiv.org/abs/1506.00974} {arXiv:1506.00974 [hep-th]} \BibitemShut
  {NoStop}%
\bibitem [{\citenamefont {Borsten}\ and\ \citenamefont
  {Duff}(2015)}]{Borsten:2015pla}%
  \BibitemOpen
  \bibfield  {author} {\bibinfo {author} {\bibfnamefont {L.}~\bibnamefont
  {Borsten}}\ and\ \bibinfo {author} {\bibfnamefont {M.~J.}\ \bibnamefont
  {Duff}},\ }\bibfield  {title} {\bibinfo {title} {{Gravity as the square of
  {Y}ang--{M}ills?}},\ }\href {https://doi.org/10.1088/0031-8949/90/10/108012}
  {\bibfield  {journal} {\bibinfo  {journal} {Phys. Scr.}\ }\textbf {\bibinfo
  {volume} {90}},\ \bibinfo {pages} {108012} (\bibinfo {year} {2015})},\
  \Eprint {https://arxiv.org/abs/1602.08267} {arXiv:1602.08267 [hep-th]}
  \BibitemShut {NoStop}%
\bibitem [{\citenamefont {White}(2018)}]{White:2017mwc}%
  \BibitemOpen
  \bibfield  {author} {\bibinfo {author} {\bibfnamefont {C.~D.}\ \bibnamefont
  {White}},\ }\bibfield  {title} {\bibinfo {title} {{The double copy: gravity
  from gluons}},\ }\href {https://doi.org/10.1080/00107514.2017.1415725}
  {\bibfield  {journal} {\bibinfo  {journal} {Contemp. Phys.}\ }\textbf
  {\bibinfo {volume} {59}},\ \bibinfo {pages} {109} (\bibinfo {year} {2018})},\
  \Eprint {https://arxiv.org/abs/1708.07056} {arXiv:1708.07056 [hep-th]}
  \BibitemShut {NoStop}%
\bibitem [{\citenamefont {Bern}\ \emph {et~al.}(2024)\citenamefont {Bern},
  \citenamefont {Carrasco}, \citenamefont {Chiodaroli}, \citenamefont
  {Johansson},\ and\ \citenamefont {Roiban}}]{Bern:2019prr}%
  \BibitemOpen
  \bibfield  {author} {\bibinfo {author} {\bibfnamefont {Z.}~\bibnamefont
  {Bern}}, \bibinfo {author} {\bibfnamefont {J.~J.}\ \bibnamefont {Carrasco}},
  \bibinfo {author} {\bibfnamefont {M.}~\bibnamefont {Chiodaroli}}, \bibinfo
  {author} {\bibfnamefont {H.}~\bibnamefont {Johansson}},\ and\ \bibinfo
  {author} {\bibfnamefont {R.}~\bibnamefont {Roiban}},\ }\bibfield  {title}
  {\bibinfo {title} {{The duality between color and kinematics and its
  applications}},\ }\href {https://doi.org/10.1088/1751-8121/ad5fd0} {\bibfield
   {journal} {\bibinfo  {journal} {J. Phys. A}\ }\textbf {\bibinfo {volume}
  {57}},\ \bibinfo {pages} {333002} (\bibinfo {year} {2024})},\ \Eprint
  {https://arxiv.org/abs/1909.01358} {arXiv:1909.01358 [hep-th]} \BibitemShut
  {NoStop}%
\bibitem [{\citenamefont {Borsten}(2020)}]{Borsten:2020bgv}%
  \BibitemOpen
  \bibfield  {author} {\bibinfo {author} {\bibfnamefont {L.}~\bibnamefont
  {Borsten}},\ }\bibfield  {title} {\bibinfo {title} {{Gravity as the square of
  gauge theory: a review}},\ }\href
  {https://doi.org/10.1007/s40766-020-00003-6} {\bibfield  {journal} {\bibinfo
  {journal} {Riv. Nuovo Cim.}\ }\textbf {\bibinfo {volume} {43}},\ \bibinfo
  {pages} {97} (\bibinfo {year} {2020})}\BibitemShut {NoStop}%
\bibitem [{\citenamefont {Adamo}\ \emph {et~al.}(2022)\citenamefont {Adamo},
  \citenamefont {Carrasco}, \citenamefont {Carrillo-Gonz\'{a}lez},
  \citenamefont {Chiodaroli}, \citenamefont {Elvang}, \citenamefont
  {Johansson}, \citenamefont {O'Connell}, \citenamefont {Roiban},\ and\
  \citenamefont {Schlotterer}}]{Adamo:2022dcm}%
  \BibitemOpen
  \bibfield  {author} {\bibinfo {author} {\bibfnamefont {T.}~\bibnamefont
  {Adamo}}, \bibinfo {author} {\bibfnamefont {J.~J.~M.}\ \bibnamefont
  {Carrasco}}, \bibinfo {author} {\bibfnamefont {M.}~\bibnamefont
  {Carrillo-Gonz\'{a}lez}}, \bibinfo {author} {\bibfnamefont {M.}~\bibnamefont
  {Chiodaroli}}, \bibinfo {author} {\bibfnamefont {H.}~\bibnamefont {Elvang}},
  \bibinfo {author} {\bibfnamefont {H.}~\bibnamefont {Johansson}}, \bibinfo
  {author} {\bibfnamefont {D.}~\bibnamefont {O'Connell}}, \bibinfo {author}
  {\bibfnamefont {R.}~\bibnamefont {Roiban}},\ and\ \bibinfo {author}
  {\bibfnamefont {O.}~\bibnamefont {Schlotterer}},\ }\bibfield  {title}
  {\bibinfo {title} {{Snowmass white paper: The double copy and its
  applications}},\ }\bibfield  {booktitle} {\emph {\bibinfo {booktitle} {{2022
  Snowmass Summer Study}}},\ }\href@noop {} {\  (\bibinfo {year} {2022})},\
  \Eprint {https://arxiv.org/abs/2204.06547} {arXiv:2204.06547 [hep-th]}
  \BibitemShut {NoStop}%
\bibitem [{\citenamefont {Witten}(1988)}]{Witten:1988ze}%
  \BibitemOpen
  \bibfield  {author} {\bibinfo {author} {\bibfnamefont {E.}~\bibnamefont
  {Witten}},\ }\bibfield  {title} {\bibinfo {title} {{Topological quantum field
  theory}},\ }\href {https://doi.org/10.1007/BF01223371} {\bibfield  {journal}
  {\bibinfo  {journal} {Commun. Math. Phys.}\ }\textbf {\bibinfo {volume}
  {117}},\ \bibinfo {pages} {353} (\bibinfo {year} {1988})}\BibitemShut
  {NoStop}%
\bibitem [{\citenamefont {Johansen}(1995)}]{Johansen:1994aw}%
  \BibitemOpen
  \bibfield  {author} {\bibinfo {author} {\bibfnamefont {A.}~\bibnamefont
  {Johansen}},\ }\bibfield  {title} {\bibinfo {title} {{Twisting of N=1 SUSY
  gauge theories and heterotic topological theories}},\ }\href
  {https://doi.org/10.1142/S0217751X9500200X} {\bibfield  {journal} {\bibinfo
  {journal} {Int. J. Mod. Phys. A}\ }\textbf {\bibinfo {volume} {10}},\
  \bibinfo {pages} {4325} (\bibinfo {year} {1995})},\ \Eprint
  {https://arxiv.org/abs/hep-th/9403017} {arXiv:hep-th/9403017 [hep-th]}
  \BibitemShut {NoStop}%
\bibitem [{\citenamefont {Kapustin}(2006)}]{Kapustin:2006hi}%
  \BibitemOpen
  \bibfield  {author} {\bibinfo {author} {\bibfnamefont {A.}~\bibnamefont
  {Kapustin}},\ }\bibfield  {title} {\bibinfo {title} {{Holomorphic reduction
  of N=2 gauge theories, Wilson-'t Hooft operators, and S-duality}},\
  }\href@noop {} {\  (\bibinfo {year} {2006})},\ \Eprint
  {https://arxiv.org/abs/hep-th/0612119} {arXiv:hep-th/0612119} \BibitemShut
  {NoStop}%
\bibitem [{\citenamefont {Costello}(2013)}]{Costello:2011np}%
  \BibitemOpen
  \bibfield  {author} {\bibinfo {author} {\bibfnamefont {K.~J.}\ \bibnamefont
  {Costello}},\ }\bibfield  {title} {\bibinfo {title} {{Notes on supersymmetric
  and holomorphic field theories in dimensions~2 and~4}},\ }\href
  {https://doi.org/10.4310/pamq.2013.v9.n1.a3} {\bibfield  {journal} {\bibinfo
  {journal} {Pure Appl. Math. Quart.}\ }\textbf {\bibinfo {volume} {9}},\
  \bibinfo {pages} {73} (\bibinfo {year} {2013})},\ \Eprint
  {https://arxiv.org/abs/1111.4234} {arXiv:1111.4234 [math.QA]} \BibitemShut
  {NoStop}%
\bibitem [{\citenamefont {Saberi}\ and\ \citenamefont
  {Williams}(2020)}]{Saberi:2019ghy}%
  \BibitemOpen
  \bibfield  {author} {\bibinfo {author} {\bibfnamefont {I.}~\bibnamefont
  {Saberi}}\ and\ \bibinfo {author} {\bibfnamefont {B.~R.}\ \bibnamefont
  {Williams}},\ }\bibfield  {title} {\bibinfo {title} {{Twisted characters and
  holomorphic symmetries}},\ }\href
  {https://doi.org/10.1007/s11005-020-01319-4} {\bibfield  {journal} {\bibinfo
  {journal} {Lett. Math. Phys.}\ }\textbf {\bibinfo {volume} {110}},\ \bibinfo
  {pages} {2779} (\bibinfo {year} {2020})},\ \Eprint
  {https://arxiv.org/abs/1906.04221} {arXiv:1906.04221 [math-ph]} \BibitemShut
  {NoStop}%
\bibitem [{\citenamefont {Elliott}\ \emph {et~al.}(2022)\citenamefont
  {Elliott}, \citenamefont {Safronov},\ and\ \citenamefont
  {Williams}}]{Elliott:2020ecf}%
  \BibitemOpen
  \bibfield  {author} {\bibinfo {author} {\bibfnamefont {C.}~\bibnamefont
  {Elliott}}, \bibinfo {author} {\bibfnamefont {P.}~\bibnamefont {Safronov}},\
  and\ \bibinfo {author} {\bibfnamefont {B.~R.}\ \bibnamefont {Williams}},\
  }\bibfield  {title} {\bibinfo {title} {{A taxonomy of twists of
  supersymmetric {Y}ang\textendash{}{M}ills theory}},\ }\href
  {https://doi.org/10.1007/s00029-022-00786-y} {\bibfield  {journal} {\bibinfo
  {journal} {Selecta Math.}\ }\textbf {\bibinfo {volume} {28}},\ \bibinfo
  {pages} {73} (\bibinfo {year} {2022})},\ \Eprint
  {https://arxiv.org/abs/2002.10517} {arXiv:2002.10517 [math-ph]} \BibitemShut
  {NoStop}%
\bibitem [{\citenamefont {Jonsson}\ \emph {et~al.}(2024)\citenamefont
  {Jonsson}, \citenamefont {Kim},\ and\ \citenamefont
  {Young}}]{Jonsson:2024uyr}%
  \BibitemOpen
  \bibfield  {author} {\bibinfo {author} {\bibfnamefont {D.~S.~H.}\
  \bibnamefont {Jonsson}}, \bibinfo {author} {\bibfnamefont {H.}~\bibnamefont
  {Kim}},\ and\ \bibinfo {author} {\bibfnamefont {C.~A.~S.}\ \bibnamefont
  {Young}},\ }\bibfield  {title} {\bibinfo {title} {{Homotopy representations
  of extended holomorphic symmetry in holomorphic twists}},\ }\href@noop {} {\
  (\bibinfo {year} {2024})},\ \Eprint {https://arxiv.org/abs/2408.00704}
  {arXiv:2408.00704 [hep-th]} \BibitemShut {NoStop}%
\bibitem [{\citenamefont {Anselmi}\ and\ \citenamefont
  {Fr\'{e}}(1993{\natexlab{a}})}]{Anselmi:1992tj}%
  \BibitemOpen
  \bibfield  {author} {\bibinfo {author} {\bibfnamefont {D.}~\bibnamefont
  {Anselmi}}\ and\ \bibinfo {author} {\bibfnamefont {P.}~\bibnamefont
  {Fr\'{e}}},\ }\bibfield  {title} {\bibinfo {title} {{Twisted N=2 supergravity
  as topological gravity in four dimensions}},\ }\href
  {https://doi.org/10.1016/0550-3213(93)90679-J} {\bibfield  {journal}
  {\bibinfo  {journal} {Nucl. Phys. B}\ }\textbf {\bibinfo {volume} {392}},\
  \bibinfo {pages} {401} (\bibinfo {year} {1993}{\natexlab{a}})},\ \Eprint
  {https://arxiv.org/abs/hep-th/9208029} {arXiv:hep-th/9208029} \BibitemShut
  {NoStop}%
\bibitem [{\citenamefont {Anselmi}\ and\ \citenamefont
  {Fr\'{e}}(1993{\natexlab{b}})}]{Anselmi:1992tz}%
  \BibitemOpen
  \bibfield  {author} {\bibinfo {author} {\bibfnamefont {D.}~\bibnamefont
  {Anselmi}}\ and\ \bibinfo {author} {\bibfnamefont {P.}~\bibnamefont
  {Fr\'{e}}},\ }\bibfield  {title} {\bibinfo {title} {{Topological twist in
  four dimensions, {R}-duality and hyperinstantons}},\ }\href
  {https://doi.org/10.1016/0550-3213(93)90481-4} {\bibfield  {journal}
  {\bibinfo  {journal} {Nucl. Phys. B}\ }\textbf {\bibinfo {volume} {404}},\
  \bibinfo {pages} {288} (\bibinfo {year} {1993}{\natexlab{b}})},\ \Eprint
  {https://arxiv.org/abs/hep-th/9211121} {arXiv:hep-th/9211121 [hep-th]}
  \BibitemShut {NoStop}%
\bibitem [{\citenamefont {Baulieu}\ \emph {et~al.}(2013)\citenamefont
  {Baulieu}, \citenamefont {Bellon},\ and\ \citenamefont
  {Reys}}]{Baulieu:2012jj}%
  \BibitemOpen
  \bibfield  {author} {\bibinfo {author} {\bibfnamefont {L.}~\bibnamefont
  {Baulieu}}, \bibinfo {author} {\bibfnamefont {M.}~\bibnamefont {Bellon}},\
  and\ \bibinfo {author} {\bibfnamefont {V.}~\bibnamefont {Reys}},\ }\bibfield
  {title} {\bibinfo {title} {{Twisted N=1, d=4 supergravity and its
  symmetries}},\ }\href {https://doi.org/10.1016/j.nuclphysb.2012.10.007}
  {\bibfield  {journal} {\bibinfo  {journal} {Nucl. Phys. B}\ }\textbf
  {\bibinfo {volume} {867}},\ \bibinfo {pages} {330} (\bibinfo {year}
  {2013})},\ \Eprint {https://arxiv.org/abs/1207.4399} {arXiv:1207.4399
  [hep-th]} \BibitemShut {NoStop}%
\bibitem [{\citenamefont {Costello}\ and\ \citenamefont
  {Li}(2016)}]{Costello:2016mgj}%
  \BibitemOpen
  \bibfield  {author} {\bibinfo {author} {\bibfnamefont {K.}~\bibnamefont
  {Costello}}\ and\ \bibinfo {author} {\bibfnamefont {S.}~\bibnamefont {Li}},\
  }\bibfield  {title} {\bibinfo {title} {{Twisted supergravity and its
  quantization}},\ }\href@noop {} {\  (\bibinfo {year} {2016})},\ \Eprint
  {https://arxiv.org/abs/1606.00365} {arXiv:1606.00365 [hep-th]} \BibitemShut
  {NoStop}%
\bibitem [{\citenamefont {Saberi}\ and\ \citenamefont
  {Williams}(2024)}]{Saberi:2021weg}%
  \BibitemOpen
  \bibfield  {author} {\bibinfo {author} {\bibfnamefont {I.}~\bibnamefont
  {Saberi}}\ and\ \bibinfo {author} {\bibfnamefont {B.~R.}\ \bibnamefont
  {Williams}},\ }\bibfield  {title} {\bibinfo {title} {{Twisting pure spinor
  superfields, with applications to supergravity}},\ }\href
  {https://doi.org/10.4310/PAMQ.2024.v20.n2.a2} {\bibfield  {journal} {\bibinfo
   {journal} {Pure Appl. Math. Quart.}\ }\textbf {\bibinfo {volume} {20}},\
  \bibinfo {pages} {645} (\bibinfo {year} {2024})},\ \Eprint
  {https://arxiv.org/abs/2106.15639} {arXiv:2106.15639 [math-ph]} \BibitemShut
  {NoStop}%
\bibitem [{\citenamefont {Costello}\ and\ \citenamefont
  {Li}(2015)}]{Costello:2015xsa}%
  \BibitemOpen
  \bibfield  {author} {\bibinfo {author} {\bibfnamefont {K.}~\bibnamefont
  {Costello}}\ and\ \bibinfo {author} {\bibfnamefont {S.}~\bibnamefont {Li}},\
  }\bibfield  {title} {\bibinfo {title} {{Quantization of open-closed BCOV
  theory, I}},\ }\href@noop {} {\  (\bibinfo {year} {2015})},\ \Eprint
  {https://arxiv.org/abs/1505.06703} {arXiv:1505.06703 [hep-th]} \BibitemShut
  {NoStop}%
\bibitem [{\citenamefont {Becchi}\ \emph {et~al.}(1976)\citenamefont {Becchi},
  \citenamefont {Rouet},\ and\ \citenamefont {Stora}}]{Becchi:1975nq}%
  \BibitemOpen
  \bibfield  {author} {\bibinfo {author} {\bibfnamefont {C.}~\bibnamefont
  {Becchi}}, \bibinfo {author} {\bibfnamefont {A.}~\bibnamefont {Rouet}},\ and\
  \bibinfo {author} {\bibfnamefont {R.}~\bibnamefont {Stora}},\ }\bibfield
  {title} {\bibinfo {title} {{Renormalization of gauge theories}},\ }\href
  {https://doi.org/10.1016/0003-4916(76)90156-1} {\bibfield  {journal}
  {\bibinfo  {journal} {Annals Phys.}\ }\textbf {\bibinfo {volume} {98}},\
  \bibinfo {pages} {287} (\bibinfo {year} {1976})}\BibitemShut {NoStop}%
\bibitem [{\citenamefont {Tyutin}(1975)}]{Tyutin:1975qk}%
  \BibitemOpen
  \bibfield  {author} {\bibinfo {author} {\bibfnamefont {I.~V.}\ \bibnamefont
  {Tyutin}},\ }\bibfield  {title} {\bibinfo {title} {{Gauge invariance in field
  theory and statistical physics in operator formalism}},\ }\href@noop {} {\
  (\bibinfo {year} {1975})},\ \bibinfo {note} {{Lebedev Physics Institute
  preprint 39 (1975)}},\ \Eprint {https://arxiv.org/abs/0812.0580}
  {arXiv:0812.0580 [hep-th]} \BibitemShut {NoStop}%
\bibitem [{\citenamefont {Batalin}\ and\ \citenamefont
  {Vilkovisky}(1981)}]{Batalin:1981jr}%
  \BibitemOpen
  \bibfield  {author} {\bibinfo {author} {\bibfnamefont {I.~A.}\ \bibnamefont
  {Batalin}}\ and\ \bibinfo {author} {\bibfnamefont {G.~A.}\ \bibnamefont
  {Vilkovisky}},\ }\bibfield  {title} {\bibinfo {title} {{Gauge algebra and
  quantization}},\ }\href {https://doi.org/10.1016/0370-2693(81)90205-7}
  {\bibfield  {journal} {\bibinfo  {journal} {Phys. Lett. B}\ }\textbf
  {\bibinfo {volume} {102}},\ \bibinfo {pages} {27} (\bibinfo {year}
  {1981})}\BibitemShut {NoStop}%
\bibitem [{\citenamefont {Batalin}\ and\ \citenamefont
  {Vilkovisky}(1983)}]{Batalin:1984jr}%
  \BibitemOpen
  \bibfield  {author} {\bibinfo {author} {\bibfnamefont {I.~A.}\ \bibnamefont
  {Batalin}}\ and\ \bibinfo {author} {\bibfnamefont {G.~A.}\ \bibnamefont
  {Vilkovisky}},\ }\bibfield  {title} {\bibinfo {title} {{Quantization of gauge
  theories with linearly dependent generators}},\ }\href
  {https://doi.org/10.1103/PhysRevD.28.2567} {\bibfield  {journal} {\bibinfo
  {journal} {Phys. Rev. D}\ }\textbf {\bibinfo {volume} {28}},\ \bibinfo
  {pages} {2567} (\bibinfo {year} {1983})},\ \bibinfo {note} {erratum: Phys.
  Rev. D 30, 508 (1984)}\BibitemShut {NoStop}%
\bibitem [{\citenamefont {Monteiro}\ and\ \citenamefont
  {O'Connell}(2011)}]{Monteiro:2011pc}%
  \BibitemOpen
  \bibfield  {author} {\bibinfo {author} {\bibfnamefont {R.}~\bibnamefont
  {Monteiro}}\ and\ \bibinfo {author} {\bibfnamefont {D.}~\bibnamefont
  {O'Connell}},\ }\bibfield  {title} {\bibinfo {title} {{The kinematic algebra
  from the self-dual sector}},\ }\href
  {https://doi.org/10.1007/JHEP07(2011)007} {\bibfield  {journal} {\bibinfo
  {journal} {JHEP}\ }\textbf {\bibinfo {volume} {1107}},\ \bibinfo {pages}
  {007}},\ \Eprint {https://arxiv.org/abs/1105.2565} {arXiv:1105.2565 [hep-th]}
  \BibitemShut {NoStop}%
\bibitem [{\citenamefont {Reiterer}(2019)}]{Reiterer:2019dys}%
  \BibitemOpen
  \bibfield  {author} {\bibinfo {author} {\bibfnamefont {M.}~\bibnamefont
  {Reiterer}},\ }\bibfield  {title} {\bibinfo {title} {{A homotopy {BV} algebra
  for {Y}ang--{M}ills and color--kinematics}},\ }\href@noop {} {\  (\bibinfo
  {year} {2019})},\ \Eprint {https://arxiv.org/abs/1912.03110}
  {arXiv:1912.03110 [math-ph]} \BibitemShut {NoStop}%
\bibitem [{\citenamefont {Anastasiou}\ \emph
  {et~al.}(2014{\natexlab{a}})\citenamefont {Anastasiou}, \citenamefont
  {Borsten}, \citenamefont {Duff}, \citenamefont {Hughes},\ and\ \citenamefont
  {Nagy}}]{Anastasiou:2014qba}%
  \BibitemOpen
  \bibfield  {author} {\bibinfo {author} {\bibfnamefont {A.}~\bibnamefont
  {Anastasiou}}, \bibinfo {author} {\bibfnamefont {L.}~\bibnamefont {Borsten}},
  \bibinfo {author} {\bibfnamefont {M.~J.}\ \bibnamefont {Duff}}, \bibinfo
  {author} {\bibfnamefont {L.~J.}\ \bibnamefont {Hughes}},\ and\ \bibinfo
  {author} {\bibfnamefont {S.}~\bibnamefont {Nagy}},\ }\bibfield  {title}
  {\bibinfo {title} {{{Y}ang--{M}ills origin of gravitational symmetries}},\
  }\href {https://doi.org/10.1103/PhysRevLett.113.231606} {\bibfield  {journal}
  {\bibinfo  {journal} {Phys. Rev. Lett.}\ }\textbf {\bibinfo {volume} {113}},\
  \bibinfo {pages} {231606} (\bibinfo {year} {2014}{\natexlab{a}})},\ \Eprint
  {https://arxiv.org/abs/1408.4434} {arXiv:1408.4434 [hep-th]} \BibitemShut
  {NoStop}%
\bibitem [{\citenamefont {Baulieu}(2011)}]{Baulieu:2010ch}%
  \BibitemOpen
  \bibfield  {author} {\bibinfo {author} {\bibfnamefont {L.}~\bibnamefont
  {Baulieu}},\ }\bibfield  {title} {\bibinfo {title} {{SU(5)-invariant
  decomposition of ten-dimensional Yang--Mills supersymmetry}},\ }\href
  {https://doi.org/10.1016/j.physletb.2010.12.044} {\bibfield  {journal}
  {\bibinfo  {journal} {Phys. Lett. B}\ }\textbf {\bibinfo {volume} {698}},\
  \bibinfo {pages} {63} (\bibinfo {year} {2011})},\ \Eprint
  {https://arxiv.org/abs/1009.3893} {arXiv:1009.3893 [hep-th]} \BibitemShut
  {NoStop}%
\bibitem [{\citenamefont {Bershadsky}\ \emph {et~al.}(1993)\citenamefont
  {Bershadsky}, \citenamefont {Cecotti}, \citenamefont {Ooguri}, \citenamefont
  {Vafa},\ and\ \citenamefont {Katz}}]{Bershadsky:1993ta}%
  \BibitemOpen
  \bibfield  {author} {\bibinfo {author} {\bibfnamefont {M.}~\bibnamefont
  {Bershadsky}}, \bibinfo {author} {\bibfnamefont {S.}~\bibnamefont {Cecotti}},
  \bibinfo {author} {\bibfnamefont {H.}~\bibnamefont {Ooguri}}, \bibinfo
  {author} {\bibfnamefont {C.}~\bibnamefont {Vafa}},\ and\ \bibinfo {author}
  {\bibfnamefont {S.}~\bibnamefont {Katz}},\ }\bibfield  {title} {\bibinfo
  {title} {{Holomorphic anomalies in topological field theories}},\ }\href
  {https://doi.org/10.1016/0550-3213(93)90548-4} {\bibfield  {journal}
  {\bibinfo  {journal} {Nucl. Phys. B}\ }\textbf {\bibinfo {volume} {405}},\
  \bibinfo {pages} {279} (\bibinfo {year} {1993})},\ \Eprint
  {https://arxiv.org/abs/hep-th/9302103} {arXiv:hep-th/9302103 [hep-th]}
  \BibitemShut {NoStop}%
\bibitem [{\citenamefont {Bershadsky}\ \emph {et~al.}(1994)\citenamefont
  {Bershadsky}, \citenamefont {Cecotti}, \citenamefont {Ooguri},\ and\
  \citenamefont {Vafa}}]{Bershadsky:1993cx}%
  \BibitemOpen
  \bibfield  {author} {\bibinfo {author} {\bibfnamefont {M.}~\bibnamefont
  {Bershadsky}}, \bibinfo {author} {\bibfnamefont {S.}~\bibnamefont {Cecotti}},
  \bibinfo {author} {\bibfnamefont {H.}~\bibnamefont {Ooguri}},\ and\ \bibinfo
  {author} {\bibfnamefont {C.}~\bibnamefont {Vafa}},\ }\bibfield  {title}
  {\bibinfo {title} {{Kodaira--Spencer theory of gravity and exact results for
  quantum string amplitudes}},\ }\href {https://doi.org/10.1007/BF02099774}
  {\bibfield  {journal} {\bibinfo  {journal} {Commun. Math. Phys.}\ }\textbf
  {\bibinfo {volume} {165}},\ \bibinfo {pages} {311} (\bibinfo {year}
  {1994})},\ \Eprint {https://arxiv.org/abs/hep-th/9309140}
  {arXiv:hep-th/9309140} \BibitemShut {NoStop}%
\bibitem [{\citenamefont {Costello}\ and\ \citenamefont
  {Li}(2012)}]{Costello:2012cy}%
  \BibitemOpen
  \bibfield  {author} {\bibinfo {author} {\bibfnamefont {K.~J.}\ \bibnamefont
  {Costello}}\ and\ \bibinfo {author} {\bibfnamefont {S.}~\bibnamefont {Li}},\
  }\bibfield  {title} {\bibinfo {title} {{Quantum BCOV theory on Calabi--Yau
  manifolds and the higher genus B-model}},\ }\href@noop {} {\  (\bibinfo
  {year} {2012})},\ \Eprint {https://arxiv.org/abs/1201.4501} {arXiv:1201.4501
  [math.QA]} \BibitemShut {NoStop}%
\bibitem [{\citenamefont {Costello}\ and\ \citenamefont
  {Gaiotto}(2025)}]{Costello:2018zrm}%
  \BibitemOpen
  \bibfield  {author} {\bibinfo {author} {\bibfnamefont {K.}~\bibnamefont
  {Costello}}\ and\ \bibinfo {author} {\bibfnamefont {D.}~\bibnamefont
  {Gaiotto}},\ }\bibfield  {title} {\bibinfo {title} {{Twisted holography}},\
  }\href {https://doi.org/10.1007/JHEP01(2025)087} {\bibfield  {journal}
  {\bibinfo  {journal} {JHEP}\ }\textbf {\bibinfo {volume} {2501}},\ \bibinfo
  {pages} {087}},\ \Eprint {https://arxiv.org/abs/1812.09257} {arXiv:1812.09257
  [hep-th]} \BibitemShut {NoStop}%
\bibitem [{\citenamefont {Costello}\ and\ \citenamefont
  {Paquette}(2021)}]{Costello:2020jbh}%
  \BibitemOpen
  \bibfield  {author} {\bibinfo {author} {\bibfnamefont {K.}~\bibnamefont
  {Costello}}\ and\ \bibinfo {author} {\bibfnamefont {N.~M.}\ \bibnamefont
  {Paquette}},\ }\bibfield  {title} {\bibinfo {title} {{Twisted supergravity
  and Koszul duality: a case study in AdS$_3$}},\ }\href
  {https://doi.org/10.1007/s00220-021-04065-3} {\bibfield  {journal} {\bibinfo
  {journal} {Commun. Math. Phys.}\ }\textbf {\bibinfo {volume} {384}},\
  \bibinfo {pages} {279} (\bibinfo {year} {2021})},\ \Eprint
  {https://arxiv.org/abs/2001.02177} {arXiv:2001.02177 [hep-th]} \BibitemShut
  {NoStop}%
\bibitem [{\citenamefont {Costello}(2016)}]{Costello:2016nkh}%
  \BibitemOpen
  \bibfield  {author} {\bibinfo {author} {\bibfnamefont {K.}~\bibnamefont
  {Costello}},\ }\bibfield  {title} {\bibinfo {title} {{M-theory in the
  Omega-background and 5-dimensional non-commutative gauge theory}},\
  }\href@noop {} {\  (\bibinfo {year} {2016})},\ \Eprint
  {https://arxiv.org/abs/1610.04144} {arXiv:1610.04144 [hep-th]} \BibitemShut
  {NoStop}%
\bibitem [{\citenamefont {Costello}\ and\ \citenamefont
  {Li}(2020)}]{Costello:2019jsy}%
  \BibitemOpen
  \bibfield  {author} {\bibinfo {author} {\bibfnamefont {K.}~\bibnamefont
  {Costello}}\ and\ \bibinfo {author} {\bibfnamefont {S.}~\bibnamefont {Li}},\
  }\bibfield  {title} {\bibinfo {title} {{Anomaly cancellation in the
  topological string}},\ }\href {https://doi.org/10.4310/ATMP.2020.v24.n7.a2}
  {\bibfield  {journal} {\bibinfo  {journal} {Adv. Theor. Math. Phys.}\
  }\textbf {\bibinfo {volume} {24}},\ \bibinfo {pages} {1723} (\bibinfo {year}
  {2020})},\ \Eprint {https://arxiv.org/abs/1905.09269} {arXiv:1905.09269
  [hep-th]} \BibitemShut {NoStop}%
\bibitem [{\citenamefont {Costello}\ and\ \citenamefont
  {Williams}(2021)}]{Costello:2021kiv}%
  \BibitemOpen
  \bibfield  {author} {\bibinfo {author} {\bibfnamefont {K.}~\bibnamefont
  {Costello}}\ and\ \bibinfo {author} {\bibfnamefont {B.~R.}\ \bibnamefont
  {Williams}},\ }\bibfield  {title} {\bibinfo {title} {{Twisted heterotic/type
  I duality}},\ }\href@noop {} {\  (\bibinfo {year} {2021})},\ \Eprint
  {https://arxiv.org/abs/2110.14616} {arXiv:2110.14616 [hep-th]} \BibitemShut
  {NoStop}%
\bibitem [{\citenamefont {Raghavendran}\ \emph {et~al.}(2023)\citenamefont
  {Raghavendran}, \citenamefont {Saberi},\ and\ \citenamefont
  {Williams}}]{Raghavendran:2021qbh}%
  \BibitemOpen
  \bibfield  {author} {\bibinfo {author} {\bibfnamefont {S.}~\bibnamefont
  {Raghavendran}}, \bibinfo {author} {\bibfnamefont {I.}~\bibnamefont
  {Saberi}},\ and\ \bibinfo {author} {\bibfnamefont {B.~R.}\ \bibnamefont
  {Williams}},\ }\bibfield  {title} {\bibinfo {title} {{Twisted
  eleven-dimensional supergravity}},\ }\href
  {https://doi.org/10.1007/s00220-023-04745-2} {\bibfield  {journal} {\bibinfo
  {journal} {Commun. Math. Phys.}\ }\textbf {\bibinfo {volume} {402}},\
  \bibinfo {pages} {1103} (\bibinfo {year} {2023})},\ \Eprint
  {https://arxiv.org/abs/2111.03049} {arXiv:2111.03049 [math-ph]} \BibitemShut
  {NoStop}%
\bibitem [{\citenamefont {Eager}\ and\ \citenamefont
  {Hahner}(2023)}]{Eager:2021ufo}%
  \BibitemOpen
  \bibfield  {author} {\bibinfo {author} {\bibfnamefont {R.}~\bibnamefont
  {Eager}}\ and\ \bibinfo {author} {\bibfnamefont {F.}~\bibnamefont {Hahner}},\
  }\bibfield  {title} {\bibinfo {title} {{Maximally twisted eleven-dimensional
  supergravity}},\ }\href {https://doi.org/10.1007/s00220-022-04516-5}
  {\bibfield  {journal} {\bibinfo  {journal} {Commun. Math. Phys.}\ }\textbf
  {\bibinfo {volume} {398}},\ \bibinfo {pages} {59} (\bibinfo {year} {2023})},\
  \Eprint {https://arxiv.org/abs/2106.15640} {arXiv:2106.15640 [hep-th]}
  \BibitemShut {NoStop}%
\bibitem [{\citenamefont {Hahner}\ and\ \citenamefont
  {Saberi}(2023)}]{Hahner:2023kts}%
  \BibitemOpen
  \bibfield  {author} {\bibinfo {author} {\bibfnamefont {F.}~\bibnamefont
  {Hahner}}\ and\ \bibinfo {author} {\bibfnamefont {I.}~\bibnamefont
  {Saberi}},\ }\bibfield  {title} {\bibinfo {title} {{Eleven-dimensional
  supergravity as a {C}alabi--{Y}au twofold}},\ }\href@noop {} {\  (\bibinfo
  {year} {2023})},\ \Eprint {https://arxiv.org/abs/2304.12371}
  {arXiv:2304.12371 [math-ph]} \BibitemShut {NoStop}%
\bibitem [{\citenamefont {Ashmore}\ \emph {et~al.}(2026)\citenamefont
  {Ashmore}, \citenamefont {Murgas~Ibarra}, \citenamefont
  {Strickland-Constable},\ and\ \citenamefont {Svanes}}]{Ashmore:2025fxr}%
  \BibitemOpen
  \bibfield  {author} {\bibinfo {author} {\bibfnamefont {A.}~\bibnamefont
  {Ashmore}}, \bibinfo {author} {\bibfnamefont {J.~J.}\ \bibnamefont
  {Murgas~Ibarra}}, \bibinfo {author} {\bibfnamefont {C.}~\bibnamefont
  {Strickland-Constable}},\ and\ \bibinfo {author} {\bibfnamefont {E.~E.}\
  \bibnamefont {Svanes}},\ }\bibfield  {title} {\bibinfo {title} {{Holomorphic
  supergravity in ten dimensions and anomaly cancellation}},\ }\href
  {https://doi.org/10.1007/JHEP03(2026)152} {\bibfield  {journal} {\bibinfo
  {journal} {JHEP}\ }\textbf {\bibinfo {volume} {2603}},\ \bibinfo {pages}
  {152}},\ \Eprint {https://arxiv.org/abs/2507.06003} {arXiv:2507.06003
  [hep-th]} \BibitemShut {NoStop}%
\bibitem [{\citenamefont {Kupka}\ \emph {et~al.}(2026)\citenamefont {Kupka},
  \citenamefont {Saberi}, \citenamefont {Strickland-Constable},\ and\
  \citenamefont {Valach}}]{Kupka:2026usx}%
  \BibitemOpen
  \bibfield  {author} {\bibinfo {author} {\bibfnamefont {J.}~\bibnamefont
  {Kupka}}, \bibinfo {author} {\bibfnamefont {I.}~\bibnamefont {Saberi}},
  \bibinfo {author} {\bibfnamefont {C.}~\bibnamefont {Strickland-Constable}},\
  and\ \bibinfo {author} {\bibfnamefont {F.}~\bibnamefont {Valach}},\
  }\bibfield  {title} {\bibinfo {title} {{Kodaira--Spencer theory for Courant
  algebroids}},\ }\href@noop {} {\  (\bibinfo {year} {2026})},\ \Eprint
  {https://arxiv.org/abs/2602.04658} {arXiv:2602.04658 [math-ph]} \BibitemShut
  {NoStop}%
\bibitem [{\citenamefont {Jonker}\ \emph {et~al.}(2026)\citenamefont {Jonker},
  \citenamefont {Kupka}, \citenamefont {Saberi}, \citenamefont
  {Strickland-Constable},\ and\ \citenamefont {Valach}}]{Jonker:2026cok}%
  \BibitemOpen
  \bibfield  {author} {\bibinfo {author} {\bibfnamefont {C.}~\bibnamefont
  {Jonker}}, \bibinfo {author} {\bibfnamefont {J.}~\bibnamefont {Kupka}},
  \bibinfo {author} {\bibfnamefont {I.}~\bibnamefont {Saberi}}, \bibinfo
  {author} {\bibfnamefont {C.}~\bibnamefont {Strickland-Constable}},\ and\
  \bibinfo {author} {\bibfnamefont {F.}~\bibnamefont {Valach}},\ }\bibfield
  {title} {\bibinfo {title} {{{K}odaira--{S}pencer theory for flux
  backgrounds}},\ }\href {https://doi.org/10.1103/y9xy-nl28} {\bibfield
  {journal} {\bibinfo  {journal} {Phys. Rev. D}\ }\textbf {\bibinfo {volume}
  {114}},\ \bibinfo {pages} {L061901} (\bibinfo {year} {2026})},\ \Eprint
  {https://arxiv.org/abs/2604.25803} {arXiv:2604.25803 [hep-th]} \BibitemShut
  {NoStop}%
\bibitem [{\citenamefont {Borsten}\ \emph {et~al.}(2014)\citenamefont
  {Borsten}, \citenamefont {Duff}, \citenamefont {Hughes},\ and\ \citenamefont
  {Nagy}}]{Borsten:2013bp}%
  \BibitemOpen
  \bibfield  {author} {\bibinfo {author} {\bibfnamefont {L.}~\bibnamefont
  {Borsten}}, \bibinfo {author} {\bibfnamefont {M.~J.}\ \bibnamefont {Duff}},
  \bibinfo {author} {\bibfnamefont {L.~J.}\ \bibnamefont {Hughes}},\ and\
  \bibinfo {author} {\bibfnamefont {S.}~\bibnamefont {Nagy}},\ }\bibfield
  {title} {\bibinfo {title} {{Magic square from {Y}ang--{M}ills squared}},\
  }\href {https://doi.org/10.1103/PhysRevLett.112.131601} {\bibfield  {journal}
  {\bibinfo  {journal} {Phys. Rev. Lett.}\ }\textbf {\bibinfo {volume} {112}},\
  \bibinfo {pages} {131601} (\bibinfo {year} {2014})},\ \Eprint
  {https://arxiv.org/abs/1301.4176} {arXiv:1301.4176 [hep-th]} \BibitemShut
  {NoStop}%
\bibitem [{\citenamefont {Anastasiou}\ \emph
  {et~al.}(2014{\natexlab{b}})\citenamefont {Anastasiou}, \citenamefont
  {Borsten}, \citenamefont {Duff}, \citenamefont {Hughes},\ and\ \citenamefont
  {Nagy}}]{Anastasiou:2013hba}%
  \BibitemOpen
  \bibfield  {author} {\bibinfo {author} {\bibfnamefont {A.}~\bibnamefont
  {Anastasiou}}, \bibinfo {author} {\bibfnamefont {L.}~\bibnamefont {Borsten}},
  \bibinfo {author} {\bibfnamefont {M.~J.}\ \bibnamefont {Duff}}, \bibinfo
  {author} {\bibfnamefont {L.~J.}\ \bibnamefont {Hughes}},\ and\ \bibinfo
  {author} {\bibfnamefont {S.}~\bibnamefont {Nagy}},\ }\bibfield  {title}
  {\bibinfo {title} {{A magic pyramid of supergravities}},\ }\href
  {https://doi.org/10.1007/JHEP04(2014)178} {\bibfield  {journal} {\bibinfo
  {journal} {JHEP}\ }\textbf {\bibinfo {volume} {1404}},\ \bibinfo {pages}
  {178}},\ \Eprint {https://arxiv.org/abs/1312.6523} {arXiv:1312.6523 [hep-th]}
  \BibitemShut {NoStop}%
\bibitem [{\citenamefont {Anastasiou}\ \emph {et~al.}(2016)\citenamefont
  {Anastasiou}, \citenamefont {Borsten}, \citenamefont {Hughes},\ and\
  \citenamefont {Nagy}}]{Anastasiou:2015vba}%
  \BibitemOpen
  \bibfield  {author} {\bibinfo {author} {\bibfnamefont {A.}~\bibnamefont
  {Anastasiou}}, \bibinfo {author} {\bibfnamefont {L.}~\bibnamefont {Borsten}},
  \bibinfo {author} {\bibfnamefont {M.~J.}\ \bibnamefont {Hughes}},\ and\
  \bibinfo {author} {\bibfnamefont {S.}~\bibnamefont {Nagy}},\ }\bibfield
  {title} {\bibinfo {title} {{Global symmetries of {Y}ang--{M}ills squared in
  various dimensions}},\ }\href {https://doi.org/10.1007/JHEP01(2016)148}
  {\bibfield  {journal} {\bibinfo  {journal} {JHEP}\ }\textbf {\bibinfo
  {volume} {1601}},\ \bibinfo {pages} {148}},\ \Eprint
  {https://arxiv.org/abs/1502.05359} {arXiv:1502.05359 [hep-th]} \BibitemShut
  {NoStop}%
\bibitem [{\citenamefont {Anastasiou}\ \emph {et~al.}(2017)\citenamefont
  {Anastasiou}, \citenamefont {Borsten}, \citenamefont {Duff}, \citenamefont
  {Hughes}, \citenamefont {Marrani}, \citenamefont {Nagy},\ and\ \citenamefont
  {Zoccali}}]{Anastasiou:2016csv}%
  \BibitemOpen
  \bibfield  {author} {\bibinfo {author} {\bibfnamefont {A.}~\bibnamefont
  {Anastasiou}}, \bibinfo {author} {\bibfnamefont {L.}~\bibnamefont {Borsten}},
  \bibinfo {author} {\bibfnamefont {M.~J.}\ \bibnamefont {Duff}}, \bibinfo
  {author} {\bibfnamefont {M.~J.}\ \bibnamefont {Hughes}}, \bibinfo {author}
  {\bibfnamefont {A.}~\bibnamefont {Marrani}}, \bibinfo {author} {\bibfnamefont
  {S.}~\bibnamefont {Nagy}},\ and\ \bibinfo {author} {\bibfnamefont
  {M.}~\bibnamefont {Zoccali}},\ }\bibfield  {title} {\bibinfo {title} {{Twin
  supergravities from {Y}ang--{M}ills theory squared}},\ }\href
  {https://doi.org/10.1103/PhysRevD.96.026013} {\bibfield  {journal} {\bibinfo
  {journal} {Phys. Rev. D}\ }\textbf {\bibinfo {volume} {96}},\ \bibinfo
  {pages} {026013} (\bibinfo {year} {2017})},\ \Eprint
  {https://arxiv.org/abs/1610.07192} {arXiv:1610.07192 [hep-th]} \BibitemShut
  {NoStop}%
\bibitem [{\citenamefont {Anastasiou}\ \emph
  {et~al.}(2018{\natexlab{a}})\citenamefont {Anastasiou}, \citenamefont
  {Borsten}, \citenamefont {Duff}, \citenamefont {Marrani}, \citenamefont
  {Nagy},\ and\ \citenamefont {Zoccali}}]{Anastasiou:2017nsz}%
  \BibitemOpen
  \bibfield  {author} {\bibinfo {author} {\bibfnamefont {A.}~\bibnamefont
  {Anastasiou}}, \bibinfo {author} {\bibfnamefont {L.}~\bibnamefont {Borsten}},
  \bibinfo {author} {\bibfnamefont {M.~J.}\ \bibnamefont {Duff}}, \bibinfo
  {author} {\bibfnamefont {A.}~\bibnamefont {Marrani}}, \bibinfo {author}
  {\bibfnamefont {S.}~\bibnamefont {Nagy}},\ and\ \bibinfo {author}
  {\bibfnamefont {M.}~\bibnamefont {Zoccali}},\ }\bibfield  {title} {\bibinfo
  {title} {{Are all supergravity theories {Y}ang--{M}ills squared?}},\ }\href
  {https://doi.org/10.1016/j.nuclphysb.2018.07.023} {\bibfield  {journal}
  {\bibinfo  {journal} {Nucl. Phys. B}\ }\textbf {\bibinfo {volume} {934}},\
  \bibinfo {pages} {606} (\bibinfo {year} {2018}{\natexlab{a}})},\ \Eprint
  {https://arxiv.org/abs/1707.03234} {arXiv:1707.03234 [hep-th]} \BibitemShut
  {NoStop}%
\bibitem [{\citenamefont {Zwiebach}(1993)}]{Zwiebach:1992ie}%
  \BibitemOpen
  \bibfield  {author} {\bibinfo {author} {\bibfnamefont {B.}~\bibnamefont
  {Zwiebach}},\ }\bibfield  {title} {\bibinfo {title} {{Closed string field
  theory: Quantum action and the Batalin--Vilkovisky master equation}},\ }\href
  {https://doi.org/10.1016/0550-3213(93)90388-6} {\bibfield  {journal}
  {\bibinfo  {journal} {Nucl. Phys. B}\ }\textbf {\bibinfo {volume} {390}},\
  \bibinfo {pages} {33} (\bibinfo {year} {1993})},\ \Eprint
  {https://arxiv.org/abs/hep-th/9206084} {arXiv:hep-th/9206084} \BibitemShut
  {NoStop}%
\bibitem [{\citenamefont {Hohm}\ and\ \citenamefont
  {Zwiebach}(2017)}]{Hohm:2017pnh}%
  \BibitemOpen
  \bibfield  {author} {\bibinfo {author} {\bibfnamefont {O.}~\bibnamefont
  {Hohm}}\ and\ \bibinfo {author} {\bibfnamefont {B.}~\bibnamefont
  {Zwiebach}},\ }\bibfield  {title} {\bibinfo {title} {{$L_{\infty}$ algebras
  and field theory}},\ }\href {https://doi.org/10.1002/prop.201700014}
  {\bibfield  {journal} {\bibinfo  {journal} {Fortschr. Phys.}\ }\textbf
  {\bibinfo {volume} {65}},\ \bibinfo {pages} {1700014} (\bibinfo {year}
  {2017})},\ \Eprint {https://arxiv.org/abs/1701.08824} {arXiv:1701.08824
  [hep-th]} \BibitemShut {NoStop}%
\bibitem [{\citenamefont {Jur\v{c}o}\ \emph
  {et~al.}(2019{\natexlab{a}})\citenamefont {Jur\v{c}o}, \citenamefont
  {Raspollini}, \citenamefont {Saemann},\ and\ \citenamefont
  {Wolf}}]{Jurco:2018sby}%
  \BibitemOpen
  \bibfield  {author} {\bibinfo {author} {\bibfnamefont {B.}~\bibnamefont
  {Jur\v{c}o}}, \bibinfo {author} {\bibfnamefont {L.}~\bibnamefont
  {Raspollini}}, \bibinfo {author} {\bibfnamefont {C.}~\bibnamefont
  {Saemann}},\ and\ \bibinfo {author} {\bibfnamefont {M.}~\bibnamefont
  {Wolf}},\ }\bibfield  {title} {\bibinfo {title} {{$L_\infty$-algebras of
  classical field theories and the {B}atalin--{V}ilkovisky formalism}},\ }\href
  {https://doi.org/10.1002/prop.201900025} {\bibfield  {journal} {\bibinfo
  {journal} {Fortschr. Phys.}\ }\textbf {\bibinfo {volume} {67}},\ \bibinfo
  {pages} {1900025} (\bibinfo {year} {2019}{\natexlab{a}})},\ \Eprint
  {https://arxiv.org/abs/1809.09899} {arXiv:1809.09899 [hep-th]} \BibitemShut
  {NoStop}%
\bibitem [{\citenamefont {Jur\v{c}o}\ \emph
  {et~al.}(2019{\natexlab{b}})\citenamefont {Jur\v{c}o}, \citenamefont
  {Macrelli}, \citenamefont {Raspollini}, \citenamefont {Saemann},\ and\
  \citenamefont {Wolf}}]{Jurco:2019bvp}%
  \BibitemOpen
  \bibfield  {author} {\bibinfo {author} {\bibfnamefont {B.}~\bibnamefont
  {Jur\v{c}o}}, \bibinfo {author} {\bibfnamefont {T.}~\bibnamefont {Macrelli}},
  \bibinfo {author} {\bibfnamefont {L.}~\bibnamefont {Raspollini}}, \bibinfo
  {author} {\bibfnamefont {C.}~\bibnamefont {Saemann}},\ and\ \bibinfo {author}
  {\bibfnamefont {M.}~\bibnamefont {Wolf}},\ }\bibfield  {title} {\bibinfo
  {title} {{$L_\infty$-algebras, the BV formalism, and classical fields}},\
  }in\ \href {https://doi.org/10.1002/prop.201910025} {\emph {\bibinfo
  {booktitle} {{Higher Structures in M-Theory, proceedings of the LMS/EPSRC
  Durham Symposium, 12--18 August 2018}}}},\ \bibinfo {series} {Fortschr.
  Phys.}, Vol.~\bibinfo {volume} {67}\ (\bibinfo {year} {2019})\ p.\ \bibinfo
  {pages} {1910025},\ \Eprint {https://arxiv.org/abs/1903.02887}
  {arXiv:1903.02887 [hep-th]} \BibitemShut {NoStop}%
\bibitem [{\citenamefont {Macrelli}\ \emph {et~al.}(2019)\citenamefont
  {Macrelli}, \citenamefont {Saemann},\ and\ \citenamefont
  {Wolf}}]{Macrelli:2019afx}%
  \BibitemOpen
  \bibfield  {author} {\bibinfo {author} {\bibfnamefont {T.}~\bibnamefont
  {Macrelli}}, \bibinfo {author} {\bibfnamefont {C.}~\bibnamefont {Saemann}},\
  and\ \bibinfo {author} {\bibfnamefont {M.}~\bibnamefont {Wolf}},\ }\bibfield
  {title} {\bibinfo {title} {{Scattering amplitude recursion relations in
  {Batalin--Vilkovisky} quantizable theories}},\ }\href
  {https://doi.org/10.1103/PhysRevD.100.045017} {\bibfield  {journal} {\bibinfo
   {journal} {Phys. Rev. D}\ }\textbf {\bibinfo {volume} {100}},\ \bibinfo
  {pages} {045017} (\bibinfo {year} {2019})},\ \Eprint
  {https://arxiv.org/abs/1903.05713} {arXiv:1903.05713 [hep-th]} \BibitemShut
  {NoStop}%
\bibitem [{\citenamefont {Jur\v{c}o}\ \emph
  {et~al.}(2020{\natexlab{a}})\citenamefont {Jur\v{c}o}, \citenamefont {Kim},
  \citenamefont {Macrelli}, \citenamefont {Saemann},\ and\ \citenamefont
  {Wolf}}]{Jurco:2020yyu}%
  \BibitemOpen
  \bibfield  {author} {\bibinfo {author} {\bibfnamefont {B.}~\bibnamefont
  {Jur\v{c}o}}, \bibinfo {author} {\bibfnamefont {H.}~\bibnamefont {Kim}},
  \bibinfo {author} {\bibfnamefont {T.}~\bibnamefont {Macrelli}}, \bibinfo
  {author} {\bibfnamefont {C.}~\bibnamefont {Saemann}},\ and\ \bibinfo {author}
  {\bibfnamefont {M.}~\bibnamefont {Wolf}},\ }\bibfield  {title} {\bibinfo
  {title} {{Perturbative quantum field theory and homotopy algebras}},\ }\href
  {https://doi.org/10.22323/1.376.0199} {\bibfield  {journal} {\bibinfo
  {journal} {PoS}\ }\textbf {\bibinfo {volume} {CORFU2019}},\ \bibinfo {pages}
  {199} (\bibinfo {year} {2020}{\natexlab{a}})},\ \Eprint
  {https://arxiv.org/abs/2002.11168} {arXiv:2002.11168 [hep-th]} \BibitemShut
  {NoStop}%
\bibitem [{\citenamefont {Saemann}\ and\ \citenamefont
  {Sfinarolakis}(2020)}]{Saemann:2020oyz}%
  \BibitemOpen
  \bibfield  {author} {\bibinfo {author} {\bibfnamefont {C.}~\bibnamefont
  {Saemann}}\ and\ \bibinfo {author} {\bibfnamefont {E.}~\bibnamefont
  {Sfinarolakis}},\ }\bibfield  {title} {\bibinfo {title} {{Symmetry factors of
  {F}eynman diagrams and the homological perturbation lemma}},\ }\href
  {https://doi.org/10.1007/JHEP12(2020)088} {\bibfield  {journal} {\bibinfo
  {journal} {JHEP}\ }\textbf {\bibinfo {volume} {2012}},\ \bibinfo {pages}
  {088}},\ \Eprint {https://arxiv.org/abs/2009.12616} {arXiv:2009.12616
  [hep-th]} \BibitemShut {NoStop}%
\bibitem [{\citenamefont {Jalali~Farahani}\ \emph {et~al.}(2024)\citenamefont
  {Jalali~Farahani}, \citenamefont {Saemann},\ and\ \citenamefont
  {Wolf}}]{JalaliFarahani:2023sfq}%
  \BibitemOpen
  \bibfield  {author} {\bibinfo {author} {\bibfnamefont {M.}~\bibnamefont
  {Jalali~Farahani}}, \bibinfo {author} {\bibfnamefont {C.}~\bibnamefont
  {Saemann}},\ and\ \bibinfo {author} {\bibfnamefont {M.}~\bibnamefont
  {Wolf}},\ }\bibfield  {title} {\bibinfo {title} {{Field theory equivalences
  as spans of $L_\infty$-algebras}},\ }\href
  {https://doi.org/10.1088/1751-8121/ad5521} {\bibfield  {journal} {\bibinfo
  {journal} {J. Phys. A}\ }\textbf {\bibinfo {volume} {57}},\ \bibinfo {pages}
  {285208} (\bibinfo {year} {2024})},\ \Eprint
  {https://arxiv.org/abs/2305.05473} {arXiv:2305.05473 [hep-th]} \BibitemShut
  {NoStop}%
\bibitem [{\citenamefont {Bonezzi}\ \emph
  {et~al.}(2023{\natexlab{a}})\citenamefont {Bonezzi}, \citenamefont
  {Chiaffrino}, \citenamefont {Diaz-Jaramillo},\ and\ \citenamefont
  {Hohm}}]{Bonezzi:2023xhn}%
  \BibitemOpen
  \bibfield  {author} {\bibinfo {author} {\bibfnamefont {R.}~\bibnamefont
  {Bonezzi}}, \bibinfo {author} {\bibfnamefont {C.}~\bibnamefont {Chiaffrino}},
  \bibinfo {author} {\bibfnamefont {F.}~\bibnamefont {Diaz-Jaramillo}},\ and\
  \bibinfo {author} {\bibfnamefont {O.}~\bibnamefont {Hohm}},\ }\bibfield
  {title} {\bibinfo {title} {{Tree-level scattering amplitudes via homotopy
  transfer}},\ }\href@noop {} {\  (\bibinfo {year} {2023}{\natexlab{a}})},\
  \Eprint {https://arxiv.org/abs/2312.09306} {arXiv:2312.09306 [hep-th]}
  \BibitemShut {NoStop}%
\bibitem [{\citenamefont {Alfonsi}\ \emph {et~al.}(2025)\citenamefont
  {Alfonsi}, \citenamefont {Borsten}, \citenamefont {Kim}, \citenamefont
  {Wolf},\ and\ \citenamefont {Young}}]{Alfonsi:2024utl}%
  \BibitemOpen
  \bibfield  {author} {\bibinfo {author} {\bibfnamefont {L.}~\bibnamefont
  {Alfonsi}}, \bibinfo {author} {\bibfnamefont {L.}~\bibnamefont {Borsten}},
  \bibinfo {author} {\bibfnamefont {H.}~\bibnamefont {Kim}}, \bibinfo {author}
  {\bibfnamefont {M.}~\bibnamefont {Wolf}},\ and\ \bibinfo {author}
  {\bibfnamefont {C.~A.~S.}\ \bibnamefont {Young}},\ }\bibfield  {title}
  {\bibinfo {title} {{Full S-matrices and Witten diagrams with (relative)
  L-infinity algebras}},\ }\href {https://doi.org/10.1007/JHEP07(2025)267}
  {\bibfield  {journal} {\bibinfo  {journal} {JHEP}\ }\textbf {\bibinfo
  {volume} {2507}},\ \bibinfo {pages} {267}},\ \Eprint
  {https://arxiv.org/abs/2412.16106} {arXiv:2412.16106 [hep-th]} \BibitemShut
  {NoStop}%
\bibitem [{\citenamefont {Doubek}\ \emph {et~al.}(2019)\citenamefont {Doubek},
  \citenamefont {Jur{\v c}o},\ and\ \citenamefont {Pulmann}}]{Doubek:2017naz}%
  \BibitemOpen
  \bibfield  {author} {\bibinfo {author} {\bibfnamefont {M.}~\bibnamefont
  {Doubek}}, \bibinfo {author} {\bibfnamefont {B.}~\bibnamefont {Jur{\v c}o}},\
  and\ \bibinfo {author} {\bibfnamefont {J.}~\bibnamefont {Pulmann}},\
  }\bibfield  {title} {\bibinfo {title} {{Quantum $L_\infty$ algebras and the
  homological perturbation lemma}},\ }\href
  {https://doi.org/10.1007/s00220-019-03375-x} {\bibfield  {journal} {\bibinfo
  {journal} {Commun. Math. Phys.}\ }\textbf {\bibinfo {volume} {367}},\
  \bibinfo {pages} {215} (\bibinfo {year} {2019})},\ \Eprint
  {https://arxiv.org/abs/1712.02696} {arXiv:1712.02696 [math-ph]} \BibitemShut
  {NoStop}%
\bibitem [{\citenamefont {Jur\v{c}o}\ \emph
  {et~al.}(2020{\natexlab{b}})\citenamefont {Jur\v{c}o}, \citenamefont
  {Macrelli}, \citenamefont {Saemann},\ and\ \citenamefont
  {Wolf}}]{Jurco:2019yfd}%
  \BibitemOpen
  \bibfield  {author} {\bibinfo {author} {\bibfnamefont {B.}~\bibnamefont
  {Jur\v{c}o}}, \bibinfo {author} {\bibfnamefont {T.}~\bibnamefont {Macrelli}},
  \bibinfo {author} {\bibfnamefont {C.}~\bibnamefont {Saemann}},\ and\ \bibinfo
  {author} {\bibfnamefont {M.}~\bibnamefont {Wolf}},\ }\bibfield  {title}
  {\bibinfo {title} {{Loop amplitudes and quantum homotopy algebras}},\ }\href
  {https://doi.org/10.1007/JHEP07(2020)003} {\bibfield  {journal} {\bibinfo
  {journal} {JHEP}\ }\textbf {\bibinfo {volume} {2007}},\ \bibinfo {pages}
  {003}},\ \Eprint {https://arxiv.org/abs/1912.06695} {arXiv:1912.06695
  [hep-th]} \BibitemShut {NoStop}%
\bibitem [{\citenamefont {Jur\v{c}o}\ \emph {et~al.}(2024)\citenamefont
  {Jur\v{c}o}, \citenamefont {Pulmann},\ and\ \citenamefont
  {Zika}}]{Jurco:2401.06110}%
  \BibitemOpen
  \bibfield  {author} {\bibinfo {author} {\bibfnamefont {B.}~\bibnamefont
  {Jur\v{c}o}}, \bibinfo {author} {\bibfnamefont {J.}~\bibnamefont {Pulmann}},\
  and\ \bibinfo {author} {\bibfnamefont {M.}~\bibnamefont {Zika}},\ }\bibfield
  {title} {\bibinfo {title} {{Lagrangian relations and quantum $L_\infty$
  algebras}},\ }\href@noop {} {\  (\bibinfo {year} {2024})},\ \Eprint
  {https://arxiv.org/abs/2401.06110} {arXiv:2401.06110 [math-ph]} \BibitemShut
  {NoStop}%
\bibitem [{\citenamefont {Jur\v{c}o}\ \emph {et~al.}(2027)\citenamefont
  {Jur\v{c}o}, \citenamefont {Pulmann},\ and\ \citenamefont
  {Zika}}]{Jurco:2026hjx}%
  \BibitemOpen
  \bibfield  {author} {\bibinfo {author} {\bibfnamefont {B.}~\bibnamefont
  {Jur\v{c}o}}, \bibinfo {author} {\bibfnamefont {J.}~\bibnamefont {Pulmann}},\
  and\ \bibinfo {author} {\bibfnamefont {M.}~\bibnamefont {Zika}},\ }\bibfield
  {title} {\bibinfo {title} {{Homotopies in Batalin--Vilkovisky formalism}},\
  }\href {https://doi.org/10.1016/j.geomphys.2026.106035} {\bibfield  {journal}
  {\bibinfo  {journal} {J. Geom. Phys.}\ }\textbf {\bibinfo {volume} {232}},\
  \bibinfo {pages} {106035} (\bibinfo {year} {2027})},\ \Eprint
  {https://arxiv.org/abs/2606.30965} {arXiv:2606.30965 [math-ph]} \BibitemShut
  {NoStop}%
\bibitem [{\citenamefont {Costello}\ and\ \citenamefont
  {Gwilliam}(2021)}]{Costello:2021jvx}%
  \BibitemOpen
  \bibfield  {author} {\bibinfo {author} {\bibfnamefont {K.}~\bibnamefont
  {Costello}}\ and\ \bibinfo {author} {\bibfnamefont {O.}~\bibnamefont
  {Gwilliam}},\ }\href {https://doi.org/10.1017/9781316678664} {\emph {\bibinfo
  {title} {{Factorization algebras in quantum field theory, vol.~II}}}}\
  (\bibinfo  {publisher} {Cambridge University Press},\ \bibinfo {year}
  {2021})\BibitemShut {NoStop}%
\bibitem [{\citenamefont {Zeitlin}(2010)}]{Zeitlin:2008cc}%
  \BibitemOpen
  \bibfield  {author} {\bibinfo {author} {\bibfnamefont {A.~M.}\ \bibnamefont
  {Zeitlin}},\ }\bibfield  {title} {\bibinfo {title} {{Conformal field theory
  and algebraic structure of gauge theory}},\ }\href
  {https://doi.org/10.1007/JHEP03(2010)056} {\bibfield  {journal} {\bibinfo
  {journal} {JHEP}\ }\textbf {\bibinfo {volume} {1003}},\ \bibinfo {pages}
  {056}},\ \Eprint {https://arxiv.org/abs/0812.1840} {arXiv:0812.1840 [hep-th]}
  \BibitemShut {NoStop}%
\bibitem [{\citenamefont {Borsten}\ \emph
  {et~al.}(2021{\natexlab{a}})\citenamefont {Borsten}, \citenamefont
  {Jur\v{c}o}, \citenamefont {Kim}, \citenamefont {Macrelli}, \citenamefont
  {Saemann},\ and\ \citenamefont {Wolf}}]{Borsten:2021hua}%
  \BibitemOpen
  \bibfield  {author} {\bibinfo {author} {\bibfnamefont {L.}~\bibnamefont
  {Borsten}}, \bibinfo {author} {\bibfnamefont {B.}~\bibnamefont {Jur\v{c}o}},
  \bibinfo {author} {\bibfnamefont {H.}~\bibnamefont {Kim}}, \bibinfo {author}
  {\bibfnamefont {T.}~\bibnamefont {Macrelli}}, \bibinfo {author}
  {\bibfnamefont {C.}~\bibnamefont {Saemann}},\ and\ \bibinfo {author}
  {\bibfnamefont {M.}~\bibnamefont {Wolf}},\ }\bibfield  {title} {\bibinfo
  {title} {{Double copy from homotopy algebras}},\ }\href
  {https://doi.org/10.1002/prop.202100075} {\bibfield  {journal} {\bibinfo
  {journal} {Fortschr. Phys.}\ }\textbf {\bibinfo {volume} {69}},\ \bibinfo
  {pages} {2100075} (\bibinfo {year} {2021}{\natexlab{a}})},\ \Eprint
  {https://arxiv.org/abs/2102.11390} {arXiv:2102.11390 [hep-th]} \BibitemShut
  {NoStop}%
\bibitem [{\citenamefont {Bonezzi}\ \emph {et~al.}(2022)\citenamefont
  {Bonezzi}, \citenamefont {D\'{i}az-Jaramillo},\ and\ \citenamefont
  {Hohm}}]{Bonezzi:2022yuh}%
  \BibitemOpen
  \bibfield  {author} {\bibinfo {author} {\bibfnamefont {R.}~\bibnamefont
  {Bonezzi}}, \bibinfo {author} {\bibfnamefont {F.}~\bibnamefont
  {D\'{i}az-Jaramillo}},\ and\ \bibinfo {author} {\bibfnamefont
  {O.}~\bibnamefont {Hohm}},\ }\bibfield  {title} {\bibinfo {title} {{The gauge
  structure of double field theory follows from {Y}ang--{M}ills theory}},\
  }\href {https://doi.org/10.1103/PhysRevD.106.026004} {\bibfield  {journal}
  {\bibinfo  {journal} {Phys. Rev. D}\ }\textbf {\bibinfo {volume} {106}},\
  \bibinfo {pages} {026004} (\bibinfo {year} {2022})},\ \Eprint
  {https://arxiv.org/abs/2203.07397} {arXiv:2203.07397 [hep-th]} \BibitemShut
  {NoStop}%
\bibitem [{\citenamefont {Bonezzi}\ \emph
  {et~al.}(2024{\natexlab{a}})\citenamefont {Bonezzi}, \citenamefont
  {Chiaffrino},\ and\ \citenamefont {Hohm}}]{Bonezzi:2024fhd}%
  \BibitemOpen
  \bibfield  {author} {\bibinfo {author} {\bibfnamefont {R.}~\bibnamefont
  {Bonezzi}}, \bibinfo {author} {\bibfnamefont {C.}~\bibnamefont
  {Chiaffrino}},\ and\ \bibinfo {author} {\bibfnamefont {O.}~\bibnamefont
  {Hohm}},\ }\bibfield  {title} {\bibinfo {title} {{Vertex operators for the
  kinematic algebra of {Y}ang--{M}ills theory}},\ }\href@noop {} {\  (\bibinfo
  {year} {2024}{\natexlab{a}})},\ \Eprint {https://arxiv.org/abs/2408.17341}
  {arXiv:2408.17341 [hep-th]} \BibitemShut {NoStop}%
\bibitem [{\citenamefont {Bonezzi}\ \emph
  {et~al.}(2025{\natexlab{a}})\citenamefont {Bonezzi}, \citenamefont
  {Chiaffrino}, \citenamefont {Hohm},\ and\ \citenamefont
  {Kallimani}}]{Bonezzi:2025bgv}%
  \BibitemOpen
  \bibfield  {author} {\bibinfo {author} {\bibfnamefont {R.}~\bibnamefont
  {Bonezzi}}, \bibinfo {author} {\bibfnamefont {C.}~\bibnamefont {Chiaffrino}},
  \bibinfo {author} {\bibfnamefont {O.}~\bibnamefont {Hohm}},\ and\ \bibinfo
  {author} {\bibfnamefont {M.~F.}\ \bibnamefont {Kallimani}},\ }\bibfield
  {title} {\bibinfo {title} {{{Y}ang--{M}ills kinematic algebra via homotopy
  transfer from a worldline operator algebra}},\ }\href
  {https://doi.org/10.1103/dn6l-2t1j} {\bibfield  {journal} {\bibinfo
  {journal} {Phys. Rev. D}\ }\textbf {\bibinfo {volume} {112}},\ \bibinfo
  {pages} {105006} (\bibinfo {year} {2025}{\natexlab{a}})},\ \Eprint
  {https://arxiv.org/abs/2508.17933} {arXiv:2508.17933 [hep-th]} \BibitemShut
  {NoStop}%
\bibitem [{\citenamefont {Koszul}(1985)}]{koszul1985crochet}%
  \BibitemOpen
  \bibfield  {author} {\bibinfo {author} {\bibfnamefont {J.-L.}\ \bibnamefont
  {Koszul}},\ }\bibfield  {title} {\bibinfo {title} {{Crochet de
  {S}chouten--{N}ijenhuis et cohomologie}},\ }\href
  {http://www.numdam.org/item?id=AST_1985__S131__257_0} {\bibfield  {journal}
  {\bibinfo  {journal} {Ast{\'e}risque}\ }\textbf {\bibinfo {volume} {131}},\
  \bibinfo {pages} {257} (\bibinfo {year} {1985})}\BibitemShut {NoStop}%
\bibitem [{\citenamefont {Borsten}\ \emph
  {et~al.}(2023{\natexlab{a}})\citenamefont {Borsten}, \citenamefont
  {Jur\v{c}o}, \citenamefont {Kim}, \citenamefont {Macrelli}, \citenamefont
  {Saemann},\ and\ \citenamefont {Wolf}}]{Borsten:2022vtg}%
  \BibitemOpen
  \bibfield  {author} {\bibinfo {author} {\bibfnamefont {L.}~\bibnamefont
  {Borsten}}, \bibinfo {author} {\bibfnamefont {B.}~\bibnamefont {Jur\v{c}o}},
  \bibinfo {author} {\bibfnamefont {H.}~\bibnamefont {Kim}}, \bibinfo {author}
  {\bibfnamefont {T.}~\bibnamefont {Macrelli}}, \bibinfo {author}
  {\bibfnamefont {C.}~\bibnamefont {Saemann}},\ and\ \bibinfo {author}
  {\bibfnamefont {M.}~\bibnamefont {Wolf}},\ }\bibfield  {title} {\bibinfo
  {title} {{Kinematic Lie algebras from twistor spaces}},\ }\href
  {https://doi.org/10.1103/PhysRevLett.131.041603} {\bibfield  {journal}
  {\bibinfo  {journal} {Phys. Rev. Lett.}\ }\textbf {\bibinfo {volume} {131}},\
  \bibinfo {pages} {041603} (\bibinfo {year} {2023}{\natexlab{a}})},\ \Eprint
  {https://arxiv.org/abs/2211.13261} {arXiv:2211.13261 [hep-th]} \BibitemShut
  {NoStop}%
\bibitem [{\citenamefont {Borsten}\ \emph {et~al.}(2022)\citenamefont
  {Borsten}, \citenamefont {Kim}, \citenamefont {Jur\v{c}o}, \citenamefont
  {Macrelli}, \citenamefont {Saemann},\ and\ \citenamefont
  {Wolf}}]{Borsten:2022ouu}%
  \BibitemOpen
  \bibfield  {author} {\bibinfo {author} {\bibfnamefont {L.}~\bibnamefont
  {Borsten}}, \bibinfo {author} {\bibfnamefont {H.}~\bibnamefont {Kim}},
  \bibinfo {author} {\bibfnamefont {B.}~\bibnamefont {Jur\v{c}o}}, \bibinfo
  {author} {\bibfnamefont {T.}~\bibnamefont {Macrelli}}, \bibinfo {author}
  {\bibfnamefont {C.}~\bibnamefont {Saemann}},\ and\ \bibinfo {author}
  {\bibfnamefont {M.}~\bibnamefont {Wolf}},\ }\bibfield  {title} {\bibinfo
  {title} {{Colour--kinematics duality, double copy, and homotopy algebras}},\
  }\href {https://doi.org/10.22323/1.414.0426} {\bibfield  {journal} {\bibinfo
  {journal} {PoS}\ }\textbf {\bibinfo {volume} {ICHEP2022}},\ \bibinfo {pages}
  {426} (\bibinfo {year} {2022})},\ \Eprint {https://arxiv.org/abs/2211.16405}
  {arXiv:2211.16405 [hep-th]} \BibitemShut {NoStop}%
\bibitem [{\citenamefont {Borsten}\ \emph
  {et~al.}(2023{\natexlab{b}})\citenamefont {Borsten}, \citenamefont
  {Jur\v{c}o}, \citenamefont {Kim}, \citenamefont {Macrelli}, \citenamefont
  {Saemann},\ and\ \citenamefont {Wolf}}]{Borsten:2023reb}%
  \BibitemOpen
  \bibfield  {author} {\bibinfo {author} {\bibfnamefont {L.}~\bibnamefont
  {Borsten}}, \bibinfo {author} {\bibfnamefont {B.}~\bibnamefont {Jur\v{c}o}},
  \bibinfo {author} {\bibfnamefont {H.}~\bibnamefont {Kim}}, \bibinfo {author}
  {\bibfnamefont {T.}~\bibnamefont {Macrelli}}, \bibinfo {author}
  {\bibfnamefont {C.}~\bibnamefont {Saemann}},\ and\ \bibinfo {author}
  {\bibfnamefont {M.}~\bibnamefont {Wolf}},\ }\bibfield  {title} {\bibinfo
  {title} {{Tree-level color--kinematics duality from pure spinor actions}},\
  }\href {https://doi.org/10.1103/PhysRevD.108.126012} {\bibfield  {journal}
  {\bibinfo  {journal} {Phys. Rev. D}\ }\textbf {\bibinfo {volume} {108}},\
  \bibinfo {pages} {126012} (\bibinfo {year} {2023}{\natexlab{b}})},\ \Eprint
  {https://arxiv.org/abs/2303.13596} {arXiv:2303.13596 [hep-th]} \BibitemShut
  {NoStop}%
\bibitem [{\citenamefont {Borsten}\ \emph {et~al.}(2024)\citenamefont
  {Borsten}, \citenamefont {Jur\v{c}o}, \citenamefont {Kim}, \citenamefont
  {Macrelli}, \citenamefont {Saemann},\ and\ \citenamefont
  {Wolf}}]{Borsten:2023ned}%
  \BibitemOpen
  \bibfield  {author} {\bibinfo {author} {\bibfnamefont {L.}~\bibnamefont
  {Borsten}}, \bibinfo {author} {\bibfnamefont {B.}~\bibnamefont {Jur\v{c}o}},
  \bibinfo {author} {\bibfnamefont {H.}~\bibnamefont {Kim}}, \bibinfo {author}
  {\bibfnamefont {T.}~\bibnamefont {Macrelli}}, \bibinfo {author}
  {\bibfnamefont {C.}~\bibnamefont {Saemann}},\ and\ \bibinfo {author}
  {\bibfnamefont {M.}~\bibnamefont {Wolf}},\ }\bibfield  {title} {\bibinfo
  {title} {{Double copy from tensor products of metric
  {BV}${}^{\blacksquare}$-algebras}},\ }\href
  {https://doi.org/10.1002/prop.202300270} {\bibfield  {journal} {\bibinfo
  {journal} {Fortschr. Phys.}\ }\textbf {\bibinfo {volume} {73}},\ \bibinfo
  {pages} {2300270} (\bibinfo {year} {2024})},\ \Eprint
  {https://arxiv.org/abs/2307.02563} {arXiv:2307.02563 [hep-th]} \BibitemShut
  {NoStop}%
\bibitem [{\citenamefont {Borsten}\ \emph
  {et~al.}(2023{\natexlab{c}})\citenamefont {Borsten}, \citenamefont
  {Jur\v{c}o}, \citenamefont {Kim}, \citenamefont {Macrelli}, \citenamefont
  {Saemann},\ and\ \citenamefont {Wolf}}]{Borsten:2023paw}%
  \BibitemOpen
  \bibfield  {author} {\bibinfo {author} {\bibfnamefont {L.}~\bibnamefont
  {Borsten}}, \bibinfo {author} {\bibfnamefont {B.}~\bibnamefont {Jur\v{c}o}},
  \bibinfo {author} {\bibfnamefont {H.}~\bibnamefont {Kim}}, \bibinfo {author}
  {\bibfnamefont {T.}~\bibnamefont {Macrelli}}, \bibinfo {author}
  {\bibfnamefont {C.}~\bibnamefont {Saemann}},\ and\ \bibinfo {author}
  {\bibfnamefont {M.}~\bibnamefont {Wolf}},\ }\bibfield  {title} {\bibinfo
  {title} {{Double-copying self-dual {Y}ang--{M}ills theory to self-dual
  gravity on twistor space}},\ }\href {https://doi.org/10.1007/JHEP11(2023)172}
  {\bibfield  {journal} {\bibinfo  {journal} {JHEP}\ }\textbf {\bibinfo
  {volume} {2311}},\ \bibinfo {pages} {172}},\ \Eprint
  {https://arxiv.org/abs/2307.10383} {arXiv:2307.10383 [hep-th]} \BibitemShut
  {NoStop}%
\bibitem [{\citenamefont {Borsten}\ \emph
  {et~al.}(2026{\natexlab{a}})\citenamefont {Borsten}, \citenamefont
  {Jur\v{c}o}, \citenamefont {Kim}, \citenamefont {Saemann},\ and\
  \citenamefont {Wolf}}]{Borsten:2024cfx}%
  \BibitemOpen
  \bibfield  {author} {\bibinfo {author} {\bibfnamefont {L.}~\bibnamefont
  {Borsten}}, \bibinfo {author} {\bibfnamefont {B.}~\bibnamefont {Jur\v{c}o}},
  \bibinfo {author} {\bibfnamefont {H.}~\bibnamefont {Kim}}, \bibinfo {author}
  {\bibfnamefont {C.}~\bibnamefont {Saemann}},\ and\ \bibinfo {author}
  {\bibfnamefont {M.}~\bibnamefont {Wolf}},\ }\bibfield  {title} {\bibinfo
  {title} {{Ambitwistor {Y}ang--{M}ills theory revisited}},\ }\href
  {https://doi.org/10.1007/s00023-025-01572-0} {\bibfield  {journal} {\bibinfo
  {journal} {Ann. H. Poincar\'e}\ }\textbf {\bibinfo {volume} {27}},\ \bibinfo
  {pages} {1755} (\bibinfo {year} {2026}{\natexlab{a}})},\ \Eprint
  {https://arxiv.org/abs/2408.16727} {arXiv:2408.16727 [hep-th]} \BibitemShut
  {NoStop}%
\bibitem [{\citenamefont {Bonezzi}\ \emph
  {et~al.}(2023{\natexlab{b}})\citenamefont {Bonezzi}, \citenamefont
  {Chiaffrino}, \citenamefont {D\'{i}az-Jaramillo},\ and\ \citenamefont
  {Hohm}}]{Bonezzi:2022bse}%
  \BibitemOpen
  \bibfield  {author} {\bibinfo {author} {\bibfnamefont {R.}~\bibnamefont
  {Bonezzi}}, \bibinfo {author} {\bibfnamefont {C.}~\bibnamefont {Chiaffrino}},
  \bibinfo {author} {\bibfnamefont {F.}~\bibnamefont {D\'{i}az-Jaramillo}},\
  and\ \bibinfo {author} {\bibfnamefont {O.}~\bibnamefont {Hohm}},\ }\bibfield
  {title} {\bibinfo {title} {{Gauge invariant double copy of {Y}ang--{M}ills
  theory: the quartic theory}},\ }\href
  {https://doi.org/10.1103/PhysRevD.107.126015} {\bibfield  {journal} {\bibinfo
   {journal} {Phys. Rev. D}\ }\textbf {\bibinfo {volume} {107}},\ \bibinfo
  {pages} {126015} (\bibinfo {year} {2023}{\natexlab{b}})},\ \Eprint
  {https://arxiv.org/abs/2212.04513} {arXiv:2212.04513 [hep-th]} \BibitemShut
  {NoStop}%
\bibitem [{\citenamefont {Borsten}\ \emph
  {et~al.}(2023{\natexlab{d}})\citenamefont {Borsten}, \citenamefont
  {Jur\v{c}o}, \citenamefont {Kim}, \citenamefont {Macrelli}, \citenamefont
  {Saemann},\ and\ \citenamefont {Wolf}}]{Borsten:2021gyl}%
  \BibitemOpen
  \bibfield  {author} {\bibinfo {author} {\bibfnamefont {L.}~\bibnamefont
  {Borsten}}, \bibinfo {author} {\bibfnamefont {B.}~\bibnamefont {Jur\v{c}o}},
  \bibinfo {author} {\bibfnamefont {H.}~\bibnamefont {Kim}}, \bibinfo {author}
  {\bibfnamefont {T.}~\bibnamefont {Macrelli}}, \bibinfo {author}
  {\bibfnamefont {C.}~\bibnamefont {Saemann}},\ and\ \bibinfo {author}
  {\bibfnamefont {M.}~\bibnamefont {Wolf}},\ }\bibfield  {title} {\bibinfo
  {title} {{Tree-level color--kinematics duality implies loop-level
  color--kinematics duality up to counterterms}},\ }\href
  {https://doi.org/10.1016/j.nuclphysb.2023.116144} {\bibfield  {journal}
  {\bibinfo  {journal} {Nucl. Phys. B}\ }\textbf {\bibinfo {volume} {989}},\
  \bibinfo {pages} {116144} (\bibinfo {year} {2023}{\natexlab{d}})},\ \Eprint
  {https://arxiv.org/abs/2108.03030} {arXiv:2108.03030 [hep-th]} \BibitemShut
  {NoStop}%
\bibitem [{\citenamefont {Bonezzi}\ \emph
  {et~al.}(2023{\natexlab{c}})\citenamefont {Bonezzi}, \citenamefont
  {Diaz-Jaramillo},\ and\ \citenamefont {Nagy}}]{Bonezzi:2023pox}%
  \BibitemOpen
  \bibfield  {author} {\bibinfo {author} {\bibfnamefont {R.}~\bibnamefont
  {Bonezzi}}, \bibinfo {author} {\bibfnamefont {F.}~\bibnamefont
  {Diaz-Jaramillo}},\ and\ \bibinfo {author} {\bibfnamefont {S.}~\bibnamefont
  {Nagy}},\ }\bibfield  {title} {\bibinfo {title} {{Gauge independent kinematic
  algebra of self-dual {Y}ang--{M}ills}},\ }\href
  {https://doi.org/10.1103/PhysRevD.108.065007} {\bibfield  {journal} {\bibinfo
   {journal} {Phys. Rev. D}\ }\textbf {\bibinfo {volume} {108}},\ \bibinfo
  {pages} {065007} (\bibinfo {year} {2023}{\natexlab{c}})},\ \Eprint
  {https://arxiv.org/abs/2306.08558} {arXiv:2306.08558 [hep-th]} \BibitemShut
  {NoStop}%
\bibitem [{\citenamefont {Bonezzi}\ \emph
  {et~al.}(2023{\natexlab{d}})\citenamefont {Bonezzi}, \citenamefont
  {Chiaffrino}, \citenamefont {D\'{i}az-Jaramillo},\ and\ \citenamefont
  {Hohm}}]{Bonezzi:2023ciu}%
  \BibitemOpen
  \bibfield  {author} {\bibinfo {author} {\bibfnamefont {R.}~\bibnamefont
  {Bonezzi}}, \bibinfo {author} {\bibfnamefont {C.}~\bibnamefont {Chiaffrino}},
  \bibinfo {author} {\bibfnamefont {F.}~\bibnamefont {D\'{i}az-Jaramillo}},\
  and\ \bibinfo {author} {\bibfnamefont {O.}~\bibnamefont {Hohm}},\ }\bibfield
  {title} {\bibinfo {title} {{Gravity = {Y}ang--{M}ills}},\ }\href
  {https://doi.org/10.3390/sym15112062} {\bibfield  {journal} {\bibinfo
  {journal} {Symmetry}\ }\textbf {\bibinfo {volume} {15}},\ \bibinfo {pages}
  {2062} (\bibinfo {year} {2023}{\natexlab{d}})},\ \Eprint
  {https://arxiv.org/abs/2306.14788} {arXiv:2306.14788 [hep-th]} \BibitemShut
  {NoStop}%
\bibitem [{\citenamefont {Ben-Shahar}\ \emph {et~al.}(2024)\citenamefont
  {Ben-Shahar}, \citenamefont {Bonechi},\ and\ \citenamefont
  {Zabzine}}]{Ben-Shahar:2024dju}%
  \BibitemOpen
  \bibfield  {author} {\bibinfo {author} {\bibfnamefont {M.}~\bibnamefont
  {Ben-Shahar}}, \bibinfo {author} {\bibfnamefont {F.}~\bibnamefont
  {Bonechi}},\ and\ \bibinfo {author} {\bibfnamefont {M.}~\bibnamefont
  {Zabzine}},\ }\bibfield  {title} {\bibinfo {title} {{Off-shell
  color-kinematics duality from codifferentials}},\ }\href@noop {} {\
  (\bibinfo {year} {2024})},\ \Eprint {https://arxiv.org/abs/2409.11484}
  {arXiv:2409.11484 [hep-th]} \BibitemShut {NoStop}%
\bibitem [{\citenamefont {Armstrong-Williams}\ \emph {et~al.}()\citenamefont
  {Armstrong-Williams}, \citenamefont {Nagy}, \citenamefont {White},\ and\
  \citenamefont {Wikeley}}]{Armstrong-Williams:2024icu}%
  \BibitemOpen
  \bibfield  {author} {\bibinfo {author} {\bibfnamefont {K.}~\bibnamefont
  {Armstrong-Williams}}, \bibinfo {author} {\bibfnamefont {S.}~\bibnamefont
  {Nagy}}, \bibinfo {author} {\bibfnamefont {C.~D.}\ \bibnamefont {White}},\
  and\ \bibinfo {author} {\bibfnamefont {S.}~\bibnamefont {Wikeley}},\
  }\bibfield  {title} {\bibinfo {title} {{What can abelian gauge theories teach
  us about kinematic algebras?}},\ }\href
  {https://doi.org/10.1007/JHEP08(2024)169} {\bibfield  {journal} {\bibinfo
  {journal} {JHEP}\ }\textbf {\bibinfo {volume} {08}},\ \bibinfo {pages}
  {169}},\ \Eprint {https://arxiv.org/abs/2401.10750} {arXiv:2401.10750
  [hep-th]} \BibitemShut {NoStop}%
\bibitem [{\citenamefont {D\'{i}az-Jaramillo}\ \emph
  {et~al.}(2025)\citenamefont {D\'{i}az-Jaramillo}, \citenamefont {Nagy},\ and\
  \citenamefont {Pizzolo}}]{Diaz-Jaramillo:2025gxw}%
  \BibitemOpen
  \bibfield  {author} {\bibinfo {author} {\bibfnamefont {F.}~\bibnamefont
  {D\'{i}az-Jaramillo}}, \bibinfo {author} {\bibfnamefont {S.}~\bibnamefont
  {Nagy}},\ and\ \bibinfo {author} {\bibfnamefont {G.}~\bibnamefont
  {Pizzolo}},\ }\bibfield  {title} {\bibinfo {title} {{Homotopy kinematic
  algebras at null infinity}},\ }\href {https://doi.org/10.1103/p945-xjlk}
  {\bibfield  {journal} {\bibinfo  {journal} {Phys. Rev. D}\ }\textbf {\bibinfo
  {volume} {112}},\ \bibinfo {pages} {086002} (\bibinfo {year} {2025})},\
  \Eprint {https://arxiv.org/abs/2503.21035} {arXiv:2503.21035 [hep-th]}
  \BibitemShut {NoStop}%
\bibitem [{\citenamefont {Bonezzi}\ \emph
  {et~al.}(2026{\natexlab{a}})\citenamefont {Bonezzi}, \citenamefont
  {Chiaffrino}, \citenamefont {Hohm},\ and\ \citenamefont
  {Kallimani}}]{Bonezzi:2026qxf}%
  \BibitemOpen
  \bibfield  {author} {\bibinfo {author} {\bibfnamefont {R.}~\bibnamefont
  {Bonezzi}}, \bibinfo {author} {\bibfnamefont {C.}~\bibnamefont {Chiaffrino}},
  \bibinfo {author} {\bibfnamefont {O.}~\bibnamefont {Hohm}},\ and\ \bibinfo
  {author} {\bibfnamefont {M.~F.}\ \bibnamefont {Kallimani}},\ }\bibfield
  {title} {\bibinfo {title} {{Color-kinematics duality from an algebra of
  superforms}},\ }\href@noop {} {\  (\bibinfo {year} {2026}{\natexlab{a}})},\
  \Eprint {https://arxiv.org/abs/2601.02478} {arXiv:2601.02478 [hep-th]}
  \BibitemShut {NoStop}%
\bibitem [{\citenamefont {Bonezzi}\ \emph
  {et~al.}(2026{\natexlab{b}})\citenamefont {Bonezzi}, \citenamefont
  {Chiaffrino}, \citenamefont {Hohm},\ and\ \citenamefont
  {Kallimani}}]{Bonezzi:2026lih}%
  \BibitemOpen
  \bibfield  {author} {\bibinfo {author} {\bibfnamefont {R.}~\bibnamefont
  {Bonezzi}}, \bibinfo {author} {\bibfnamefont {C.}~\bibnamefont {Chiaffrino}},
  \bibinfo {author} {\bibfnamefont {O.}~\bibnamefont {Hohm}},\ and\ \bibinfo
  {author} {\bibfnamefont {M.~F.}\ \bibnamefont {Kallimani}},\ }\bibfield
  {title} {\bibinfo {title} {{Off-shell color-kinematics duality for self-dual
  {Y}ang--{M}ills theory}},\ }\href@noop {} {\  (\bibinfo {year}
  {2026}{\natexlab{b}})},\ \Eprint {https://arxiv.org/abs/2612.06426}
  {arXiv:2612.06426 [hep-th]} \BibitemShut {NoStop}%
\bibitem [{\citenamefont {Borsten}\ \emph
  {et~al.}(2026{\natexlab{b}})\citenamefont {Borsten}, \citenamefont
  {Kanakaris},\ and\ \citenamefont {Kim}}]{Borsten:2026rfz}%
  \BibitemOpen
  \bibfield  {author} {\bibinfo {author} {\bibfnamefont {L.}~\bibnamefont
  {Borsten}}, \bibinfo {author} {\bibfnamefont {D.}~\bibnamefont {Kanakaris}},\
  and\ \bibinfo {author} {\bibfnamefont {H.}~\bibnamefont {Kim}},\ }\bibfield
  {title} {\bibinfo {title} {{Higher-order analogues of colour-kinematics
  duality in first-order {Y}ang--{M}ills {F}eynman diagrams}},\ }\href@noop {}
  {\  (\bibinfo {year} {2026}{\natexlab{b}})},\ \Eprint
  {https://arxiv.org/abs/2608.15393} {arXiv:2608.15393 [hep-th]} \BibitemShut
  {NoStop}%
\bibitem [{\citenamefont {Medina-Mardones}\ and\ \citenamefont
  {Vallette}(2025)}]{Medina-Mardones:2512.12948}%
  \BibitemOpen
  \bibfield  {author} {\bibinfo {author} {\bibfnamefont {A.~M.}\ \bibnamefont
  {Medina-Mardones}}\ and\ \bibinfo {author} {\bibfnamefont {B.}~\bibnamefont
  {Vallette}},\ }\bibfield  {title} {\bibinfo {title} {{Operadic calculus for
  higher colour-kinematics duality}},\ }\href@noop {} {\  (\bibinfo {year}
  {2025})},\ \Eprint {https://arxiv.org/abs/2512.12948} {arXiv:2512.12948
  [math-ph]} \BibitemShut {NoStop}%
\bibitem [{\citenamefont {Borsten}\ \emph {et~al.}(2027)\citenamefont
  {Borsten}, \citenamefont {Jalali~Farahani}, \citenamefont {Jur{\v c}o},
  \citenamefont {Kim}, \citenamefont {Saemann},\ and\ \citenamefont
  {Wolf}}]{Borsten:2026aa}%
  \BibitemOpen
  \bibfield  {author} {\bibinfo {author} {\bibfnamefont {L.}~\bibnamefont
  {Borsten}}, \bibinfo {author} {\bibfnamefont {M.}~\bibnamefont
  {Jalali~Farahani}}, \bibinfo {author} {\bibfnamefont {B.}~\bibnamefont
  {Jur{\v c}o}}, \bibinfo {author} {\bibfnamefont {H.}~\bibnamefont {Kim}},
  \bibinfo {author} {\bibfnamefont {C.}~\bibnamefont {Saemann}},\ and\ \bibinfo
  {author} {\bibfnamefont {M.}~\bibnamefont {Wolf}},\ }\bibfield  {title}
  {\bibinfo {title} {{The derived double copy and its applications to
  supergravity twists}}} (\bibinfo {year} {2027}),\ \bibinfo {note} {in
  preparation}\BibitemShut {NoStop}%
\bibitem [{\citenamefont {Ben-Shahar}\ and\ \citenamefont
  {Guillen}(2021)}]{Ben-Shahar:2021doh}%
  \BibitemOpen
  \bibfield  {author} {\bibinfo {author} {\bibfnamefont {M.}~\bibnamefont
  {Ben-Shahar}}\ and\ \bibinfo {author} {\bibfnamefont {M.}~\bibnamefont
  {Guillen}},\ }\bibfield  {title} {\bibinfo {title} {{10D
  super-{Y}ang--{M}ills scattering amplitudes from its pure spinor action}},\
  }\href {https://doi.org/10.1007/JHEP12(2021)014} {\bibfield  {journal}
  {\bibinfo  {journal} {JHEP}\ }\textbf {\bibinfo {volume} {2112}},\ \bibinfo
  {pages} {014}},\ \Eprint {https://arxiv.org/abs/2108.11708} {arXiv:2108.11708
  [hep-th]} \BibitemShut {NoStop}%
\bibitem [{\citenamefont {Okubo}\ and\ \citenamefont
  {Tosa}(1979)}]{Okubo:1979gt}%
  \BibitemOpen
  \bibfield  {author} {\bibinfo {author} {\bibfnamefont {S.}~\bibnamefont
  {Okubo}}\ and\ \bibinfo {author} {\bibfnamefont {Y.}~\bibnamefont {Tosa}},\
  }\bibfield  {title} {\bibinfo {title} {{Duffin--Kemmer formulation of gauge
  theories}},\ }\href {https://doi.org/10.1103/PhysRevD.20.462} {\bibfield
  {journal} {\bibinfo  {journal} {Phys. Rev. D}\ }\textbf {\bibinfo {volume}
  {20}},\ \bibinfo {pages} {462} (\bibinfo {year} {1979})},\ \bibinfo {note}
  {erratum: Phys. Rev. D 23, 1468 (1981)}\BibitemShut {NoStop}%
\bibitem [{\citenamefont {Loday}\ and\ \citenamefont
  {Vallette}(2012)}]{Loday:2012aa}%
  \BibitemOpen
  \bibfield  {author} {\bibinfo {author} {\bibfnamefont {J.-L.}\ \bibnamefont
  {Loday}}\ and\ \bibinfo {author} {\bibfnamefont {B.}~\bibnamefont
  {Vallette}},\ }\href {https://doi.org/10.1007/978-3-642-30362-3} {\emph
  {\bibinfo {title} {{Algebraic operads}}}}\ (\bibinfo  {publisher}
  {Springer},\ \bibinfo {year} {2012})\BibitemShut {NoStop}%
\bibitem [{\citenamefont {Hull}\ and\ \citenamefont
  {Zwiebach}(2009)}]{Hull:2009mi}%
  \BibitemOpen
  \bibfield  {author} {\bibinfo {author} {\bibfnamefont {C.}~\bibnamefont
  {Hull}}\ and\ \bibinfo {author} {\bibfnamefont {B.}~\bibnamefont
  {Zwiebach}},\ }\bibfield  {title} {\bibinfo {title} {{Double field theory}},\
  }\href {https://doi.org/10.1088/1126-6708/2009/09/099} {\bibfield  {journal}
  {\bibinfo  {journal} {JHEP}\ }\textbf {\bibinfo {volume} {0909}},\ \bibinfo
  {pages} {099}},\ \Eprint {https://arxiv.org/abs/0904.4664} {arXiv:0904.4664
  [hep-th]} \BibitemShut {NoStop}%
\bibitem [{\citenamefont {Hohm}(2011)}]{Hohm:2011dz}%
  \BibitemOpen
  \bibfield  {author} {\bibinfo {author} {\bibfnamefont {O.}~\bibnamefont
  {Hohm}},\ }\bibfield  {title} {\bibinfo {title} {{On factorizations in
  perturbative quantum gravity}},\ }\href
  {https://doi.org/10.1007/JHEP04(2011)103} {\bibfield  {journal} {\bibinfo
  {journal} {JHEP}\ }\textbf {\bibinfo {volume} {1104}},\ \bibinfo {pages}
  {103}},\ \Eprint {https://arxiv.org/abs/1103.0032} {arXiv:1103.0032 [hep-th]}
  \BibitemShut {NoStop}%
\bibitem [{\citenamefont {D\'{i}az-Jaramillo}\ \emph
  {et~al.}(2022)\citenamefont {D\'{i}az-Jaramillo}, \citenamefont {Hohm},\ and\
  \citenamefont {Plefka}}]{Diaz-Jaramillo:2021wtl}%
  \BibitemOpen
  \bibfield  {author} {\bibinfo {author} {\bibfnamefont {F.}~\bibnamefont
  {D\'{i}az-Jaramillo}}, \bibinfo {author} {\bibfnamefont {O.}~\bibnamefont
  {Hohm}},\ and\ \bibinfo {author} {\bibfnamefont {J.}~\bibnamefont {Plefka}},\
  }\bibfield  {title} {\bibinfo {title} {{Double field theory as the double
  copy of {Y}ang--{M}ills}},\ }\href
  {https://doi.org/10.1103/PhysRevD.105.045012} {\bibfield  {journal} {\bibinfo
   {journal} {Phys. Rev. D}\ }\textbf {\bibinfo {volume} {105}},\ \bibinfo
  {pages} {045012} (\bibinfo {year} {2022})},\ \Eprint
  {https://arxiv.org/abs/2109.01153} {arXiv:2109.01153 [hep-th]} \BibitemShut
  {NoStop}%
\bibitem [{\citenamefont {Bonezzi}\ \emph
  {et~al.}(2023{\natexlab{e}})\citenamefont {Bonezzi}, \citenamefont
  {Chiaffrino}, \citenamefont {Diaz-Jaramillo},\ and\ \citenamefont
  {Hohm}}]{Bonezzi:2023ced}%
  \BibitemOpen
  \bibfield  {author} {\bibinfo {author} {\bibfnamefont {R.}~\bibnamefont
  {Bonezzi}}, \bibinfo {author} {\bibfnamefont {C.}~\bibnamefont {Chiaffrino}},
  \bibinfo {author} {\bibfnamefont {F.}~\bibnamefont {Diaz-Jaramillo}},\ and\
  \bibinfo {author} {\bibfnamefont {O.}~\bibnamefont {Hohm}},\ }\bibfield
  {title} {\bibinfo {title} {{Weakly constrained double field theory: the
  quartic theory}},\ }\href@noop {} {\  (\bibinfo {year}
  {2023}{\natexlab{e}})},\ \Eprint {https://arxiv.org/abs/2306.00609}
  {arXiv:2306.00609 [hep-th]} \BibitemShut {NoStop}%
\bibitem [{\citenamefont {Anastasiou}\ \emph
  {et~al.}(2018{\natexlab{b}})\citenamefont {Anastasiou}, \citenamefont
  {Borsten}, \citenamefont {Duff}, \citenamefont {Nagy},\ and\ \citenamefont
  {Zoccali}}]{Anastasiou:2018rdx}%
  \BibitemOpen
  \bibfield  {author} {\bibinfo {author} {\bibfnamefont {A.}~\bibnamefont
  {Anastasiou}}, \bibinfo {author} {\bibfnamefont {L.}~\bibnamefont {Borsten}},
  \bibinfo {author} {\bibfnamefont {M.~J.}\ \bibnamefont {Duff}}, \bibinfo
  {author} {\bibfnamefont {S.}~\bibnamefont {Nagy}},\ and\ \bibinfo {author}
  {\bibfnamefont {M.}~\bibnamefont {Zoccali}},\ }\bibfield  {title} {\bibinfo
  {title} {{Gravity as gauge theory squared: a ghost story}},\ }\href
  {https://doi.org/10.1103/PhysRevLett.121.211601} {\bibfield  {journal}
  {\bibinfo  {journal} {Phys. Rev. Lett.}\ }\textbf {\bibinfo {volume} {121}},\
  \bibinfo {pages} {211601} (\bibinfo {year} {2018}{\natexlab{b}})},\ \Eprint
  {https://arxiv.org/abs/1807.02486} {arXiv:1807.02486 [hep-th]} \BibitemShut
  {NoStop}%
\bibitem [{\citenamefont {Luna}\ \emph {et~al.}(2020)\citenamefont {Luna},
  \citenamefont {Nagy},\ and\ \citenamefont {White}}]{Luna:2020adi}%
  \BibitemOpen
  \bibfield  {author} {\bibinfo {author} {\bibfnamefont {A.}~\bibnamefont
  {Luna}}, \bibinfo {author} {\bibfnamefont {S.}~\bibnamefont {Nagy}},\ and\
  \bibinfo {author} {\bibfnamefont {C.~D.}\ \bibnamefont {White}},\ }\bibfield
  {title} {\bibinfo {title} {{The convolutional double copy: a case study with
  a point}},\ }\href {https://doi.org/10.1007/JHEP09(2020)062} {\bibfield
  {journal} {\bibinfo  {journal} {JHEP}\ }\textbf {\bibinfo {volume} {2009}},\
  \bibinfo {pages} {062}},\ \Eprint {https://arxiv.org/abs/2004.11254}
  {arXiv:2004.11254 [hep-th]} \BibitemShut {NoStop}%
\bibitem [{\citenamefont {Borsten}\ and\ \citenamefont
  {Nagy}(2020)}]{Borsten:2020xbt}%
  \BibitemOpen
  \bibfield  {author} {\bibinfo {author} {\bibfnamefont {L.}~\bibnamefont
  {Borsten}}\ and\ \bibinfo {author} {\bibfnamefont {S.}~\bibnamefont {Nagy}},\
  }\bibfield  {title} {\bibinfo {title} {{The pure {B}{R}{S}{T}
  {E}instein--{H}ilbert {L}agrangian from the double-copy to cubic order}},\
  }\href {https://doi.org/10.1007/JHEP07(2020)093} {\bibfield  {journal}
  {\bibinfo  {journal} {JHEP}\ }\textbf {\bibinfo {volume} {2007}},\ \bibinfo
  {pages} {093}},\ \Eprint {https://arxiv.org/abs/2004.14945} {arXiv:2004.14945
  [hep-th]} \BibitemShut {NoStop}%
\bibitem [{\citenamefont {Borsten}\ \emph
  {et~al.}(2021{\natexlab{b}})\citenamefont {Borsten}, \citenamefont
  {Jur\v{c}o}, \citenamefont {Kim}, \citenamefont {Macrelli}, \citenamefont
  {Saemann},\ and\ \citenamefont {Wolf}}]{Borsten:2020zgj}%
  \BibitemOpen
  \bibfield  {author} {\bibinfo {author} {\bibfnamefont {L.}~\bibnamefont
  {Borsten}}, \bibinfo {author} {\bibfnamefont {B.}~\bibnamefont {Jur\v{c}o}},
  \bibinfo {author} {\bibfnamefont {H.}~\bibnamefont {Kim}}, \bibinfo {author}
  {\bibfnamefont {T.}~\bibnamefont {Macrelli}}, \bibinfo {author}
  {\bibfnamefont {C.}~\bibnamefont {Saemann}},\ and\ \bibinfo {author}
  {\bibfnamefont {M.}~\bibnamefont {Wolf}},\ }\bibfield  {title} {\bibinfo
  {title} {{{BRST}--{L}agrangian double copy of {Y}ang--{M}ills theory}},\
  }\href {https://doi.org/10.1103/PhysRevLett.126.191601} {\bibfield  {journal}
  {\bibinfo  {journal} {Phys. Rev. Lett.}\ }\textbf {\bibinfo {volume} {126}},\
  \bibinfo {pages} {191601} (\bibinfo {year} {2021}{\natexlab{b}})},\ \Eprint
  {https://arxiv.org/abs/2007.13803} {arXiv:2007.13803 [hep-th]} \BibitemShut
  {NoStop}%
\bibitem [{\citenamefont {Bonezzi}\ \emph
  {et~al.}(2024{\natexlab{b}})\citenamefont {Bonezzi}, \citenamefont
  {Chiaffrino}, \citenamefont {Diaz-Jaramillo},\ and\ \citenamefont
  {Hohm}}]{Bonezzi:2023lkx}%
  \BibitemOpen
  \bibfield  {author} {\bibinfo {author} {\bibfnamefont {R.}~\bibnamefont
  {Bonezzi}}, \bibinfo {author} {\bibfnamefont {C.}~\bibnamefont {Chiaffrino}},
  \bibinfo {author} {\bibfnamefont {F.}~\bibnamefont {Diaz-Jaramillo}},\ and\
  \bibinfo {author} {\bibfnamefont {O.}~\bibnamefont {Hohm}},\ }\bibfield
  {title} {\bibinfo {title} {{Weakly constrained double field theory as the
  double copy of {Y}ang--{M}ills theory}},\ }\href
  {https://doi.org/10.1103/PhysRevD.109.066020} {\bibfield  {journal} {\bibinfo
   {journal} {Phys. Rev. D}\ }\textbf {\bibinfo {volume} {109}},\ \bibinfo
  {pages} {066020} (\bibinfo {year} {2024}{\natexlab{b}})},\ \Eprint
  {https://arxiv.org/abs/2309.03289} {arXiv:2309.03289 [hep-th]} \BibitemShut
  {NoStop}%
\bibitem [{\citenamefont {Bonezzi}\ \emph
  {et~al.}(2025{\natexlab{b}})\citenamefont {Bonezzi}, \citenamefont {Casale},\
  and\ \citenamefont {Hohm}}]{Bonezzi:2025anl}%
  \BibitemOpen
  \bibfield  {author} {\bibinfo {author} {\bibfnamefont {R.}~\bibnamefont
  {Bonezzi}}, \bibinfo {author} {\bibfnamefont {G.}~\bibnamefont {Casale}},\
  and\ \bibinfo {author} {\bibfnamefont {O.}~\bibnamefont {Hohm}},\ }\bibfield
  {title} {\bibinfo {title} {{The double copy of maximal supersymmetry in
  $D=4$}},\ }\href {https://doi.org/10.1007/JHEP05(2025)131} {\bibfield
  {journal} {\bibinfo  {journal} {JHEP}\ }\textbf {\bibinfo {volume} {2505}},\
  \bibinfo {pages} {131}},\ \Eprint {https://arxiv.org/abs/2501.02058}
  {arXiv:2501.02058 [hep-th]} \BibitemShut {NoStop}%
\bibitem [{\citenamefont {Bonezzi}\ \emph
  {et~al.}(2026{\natexlab{c}})\citenamefont {Bonezzi}, \citenamefont {Casale},\
  and\ \citenamefont {Hohm}}]{Bonezzi:2025bvl}%
  \BibitemOpen
  \bibfield  {author} {\bibinfo {author} {\bibfnamefont {R.}~\bibnamefont
  {Bonezzi}}, \bibinfo {author} {\bibfnamefont {G.}~\bibnamefont {Casale}},\
  and\ \bibinfo {author} {\bibfnamefont {O.}~\bibnamefont {Hohm}},\ }\bibfield
  {title} {\bibinfo {title} {{The double copy of maximal supersymmetry in
  $D=10$}},\ }\href {https://doi.org/10.1007/JHEP01(2026)110} {\bibfield
  {journal} {\bibinfo  {journal} {JHEP}\ }\textbf {\bibinfo {volume} {2601}},\
  \bibinfo {pages} {110}},\ \Eprint {https://arxiv.org/abs/2508.11753}
  {arXiv:2508.11753 [hep-th]} \BibitemShut {NoStop}%
\bibitem [{\citenamefont {Ben-Shahar}\ \emph {et~al.}(2026)\citenamefont
  {Ben-Shahar}, \citenamefont {Bonechi},\ and\ \citenamefont
  {Zabzine}}]{Ben-Shahar:2025dci}%
  \BibitemOpen
  \bibfield  {author} {\bibinfo {author} {\bibfnamefont {M.}~\bibnamefont
  {Ben-Shahar}}, \bibinfo {author} {\bibfnamefont {F.}~\bibnamefont
  {Bonechi}},\ and\ \bibinfo {author} {\bibfnamefont {M.}~\bibnamefont
  {Zabzine}},\ }\bibfield  {title} {\bibinfo {title} {{Off-shell double copy
  theories in BV}},\ }\href {https://doi.org/10.1007/s00220-026-05609-1}
  {\bibfield  {journal} {\bibinfo  {journal} {Commun. Math. Phys.}\ }\textbf
  {\bibinfo {volume} {407}},\ \bibinfo {pages} {107} (\bibinfo {year}
  {2026})},\ \Eprint {https://arxiv.org/abs/2506.09869} {arXiv:2506.09869
  [hep-th]} \BibitemShut {NoStop}%
\bibitem [{\citenamefont {Bonezzi}\ \emph
  {et~al.}(2024{\natexlab{c}})\citenamefont {Bonezzi}, \citenamefont
  {Diaz-Jaramillo},\ and\ \citenamefont {Hohm}}]{Bonezzi:2024dlv}%
  \BibitemOpen
  \bibfield  {author} {\bibinfo {author} {\bibfnamefont {R.}~\bibnamefont
  {Bonezzi}}, \bibinfo {author} {\bibfnamefont {F.}~\bibnamefont
  {Diaz-Jaramillo}},\ and\ \bibinfo {author} {\bibfnamefont {O.}~\bibnamefont
  {Hohm}},\ }\bibfield  {title} {\bibinfo {title} {{Double copy of 3D
  {C}hern--{S}imons theory and 6D Kodaira--Spencer gravity}},\ }\href
  {https://doi.org/10.1103/PhysRevD.110.045024} {\bibfield  {journal} {\bibinfo
   {journal} {Phys. Rev. D}\ }\textbf {\bibinfo {volume} {110}},\ \bibinfo
  {pages} {045024} (\bibinfo {year} {2024}{\natexlab{c}})},\ \Eprint
  {https://arxiv.org/abs/2404.16830} {arXiv:2404.16830 [hep-th]} \BibitemShut
  {NoStop}%
\bibitem [{\citenamefont {Hohm}(2026)}]{Hohm:2026sff}%
  \BibitemOpen
  \bibfield  {author} {\bibinfo {author} {\bibfnamefont {O.}~\bibnamefont
  {Hohm}},\ }\bibfield  {title} {\bibinfo {title} {{A local action for
  Kodaira--Spencer gravity}},\ }\href@noop {} {\  (\bibinfo {year} {2026})},\
  \Eprint {https://arxiv.org/abs/2611.00213} {arXiv:2611.00213 [hep-th]}
  \BibitemShut {NoStop}%
\bibitem [{\citenamefont {Kraft}\ and\ \citenamefont
  {Schnitzer}(2024)}]{Kraft:2022efy}%
  \BibitemOpen
  \bibfield  {author} {\bibinfo {author} {\bibfnamefont {A.}~\bibnamefont
  {Kraft}}\ and\ \bibinfo {author} {\bibfnamefont {J.}~\bibnamefont
  {Schnitzer}},\ }\bibfield  {title} {\bibinfo {title} {{An introduction to
  {$L_\infty$}-algebras and their homotopy theory}},\ }\href
  {https://doi.org/10.1142/S0129055X23300066} {\bibfield  {journal} {\bibinfo
  {journal} {Rev. Math. Phys.}\ }\textbf {\bibinfo {volume} {36}},\ \bibinfo
  {pages} {2330006} (\bibinfo {year} {2024})},\ \Eprint
  {https://arxiv.org/abs/2207.01861} {arXiv:2207.01861 [math.QA]} \BibitemShut
  {NoStop}%
\bibitem [{\citenamefont {Borsten}\ \emph
  {et~al.}(2025{\natexlab{a}})\citenamefont {Borsten}, \citenamefont {Jonsson},
  \citenamefont {Kanakaris},\ and\ \citenamefont {Kim}}]{Borsten:2025hrn}%
  \BibitemOpen
  \bibfield  {author} {\bibinfo {author} {\bibfnamefont {L.}~\bibnamefont
  {Borsten}}, \bibinfo {author} {\bibfnamefont {S.}~\bibnamefont {Jonsson}},
  \bibinfo {author} {\bibfnamefont {D.}~\bibnamefont {Kanakaris}},\ and\
  \bibinfo {author} {\bibfnamefont {H.}~\bibnamefont {Kim}},\ }\bibfield
  {title} {\bibinfo {title} {{Twisted homotopy algebras: supersymmetric twists,
  spontaneous symmetry breaking, anomalies and localisation}},\ }\href@noop {}
  {\  (\bibinfo {year} {2025}{\natexlab{a}})},\ \Eprint
  {https://arxiv.org/abs/2508.05134} {arXiv:2508.05134 [hep-th]} \BibitemShut
  {NoStop}%
\bibitem [{\citenamefont {Borsten}\ \emph
  {et~al.}(2025{\natexlab{b}})\citenamefont {Borsten}, \citenamefont
  {Kanakaris},\ and\ \citenamefont {Kim}}]{Borsten:2025dyv}%
  \BibitemOpen
  \bibfield  {author} {\bibinfo {author} {\bibfnamefont {L.}~\bibnamefont
  {Borsten}}, \bibinfo {author} {\bibfnamefont {D.}~\bibnamefont {Kanakaris}},\
  and\ \bibinfo {author} {\bibfnamefont {H.}~\bibnamefont {Kim}},\ }\bibfield
  {title} {\bibinfo {title} {{Localisation with on-shell supersymmetry algebras
  via the Batalin--Vilkovisky formalism: Localisation as gauge fixing}},\
  }\href@noop {} {\  (\bibinfo {year} {2025}{\natexlab{b}})},\ \Eprint
  {https://arxiv.org/abs/2511.01810} {arXiv:2511.01810 [hep-th]} \BibitemShut
  {NoStop}%
\bibitem [{\citenamefont {Sen}(2016{\natexlab{a}})}]{Sen:2015uaa}%
  \BibitemOpen
  \bibfield  {author} {\bibinfo {author} {\bibfnamefont {A.}~\bibnamefont
  {Sen}},\ }\bibfield  {title} {\bibinfo {title} {{{BV} master action for
  heterotic and type {II} string field theories}},\ }\href
  {https://doi.org/10.1007/JHEP02(2016)087} {\bibfield  {journal} {\bibinfo
  {journal} {JHEP}\ }\textbf {\bibinfo {volume} {1602}},\ \bibinfo {pages}
  {087}},\ \Eprint {https://arxiv.org/abs/1508.05387} {arXiv:1508.05387
  [hep-th]} \BibitemShut {NoStop}%
\bibitem [{\citenamefont {Sen}(2016{\natexlab{b}})}]{Sen:2015nph}%
  \BibitemOpen
  \bibfield  {author} {\bibinfo {author} {\bibfnamefont {A.}~\bibnamefont
  {Sen}},\ }\bibfield  {title} {\bibinfo {title} {{Covariant action for type
  {IIB} supergravity}},\ }\href {https://doi.org/10.1007/JHEP07(2016)017}
  {\bibfield  {journal} {\bibinfo  {journal} {JHEP}\ }\textbf {\bibinfo
  {volume} {1607}},\ \bibinfo {pages} {017}},\ \Eprint
  {https://arxiv.org/abs/1511.08220} {arXiv:1511.08220 [hep-th]} \BibitemShut
  {NoStop}%
\bibitem [{\citenamefont {Rist}\ \emph {et~al.}(2021)\citenamefont {Rist},
  \citenamefont {Saemann},\ and\ \citenamefont {van~der Worp}}]{Rist:2020uaa}%
  \BibitemOpen
  \bibfield  {author} {\bibinfo {author} {\bibfnamefont {D.}~\bibnamefont
  {Rist}}, \bibinfo {author} {\bibfnamefont {C.}~\bibnamefont {Saemann}},\ and\
  \bibinfo {author} {\bibfnamefont {M.}~\bibnamefont {van~der Worp}},\
  }\bibfield  {title} {\bibinfo {title} {{Towards an {M}5-brane model {III}:
  {S}elf-duality from additional trivial fields}},\ }\href
  {https://doi.org/10.1007/JHEP06(2021)036} {\bibfield  {journal} {\bibinfo
  {journal} {JHEP}\ }\textbf {\bibinfo {volume} {2106}},\ \bibinfo {pages}
  {036}},\ \Eprint {https://arxiv.org/abs/2012.09253} {arXiv:2012.09253
  [hep-th]} \BibitemShut {NoStop}%
\bibitem [{\citenamefont {Mamade}\ and\ \citenamefont
  {Zwiebach}(2025)}]{Mamade:2025jbs}%
  \BibitemOpen
  \bibfield  {author} {\bibinfo {author} {\bibfnamefont {R.~A.}\ \bibnamefont
  {Mamade}}\ and\ \bibinfo {author} {\bibfnamefont {B.}~\bibnamefont
  {Zwiebach}},\ }\bibfield  {title} {\bibinfo {title} {{Type {II} {RR} string
  fields and exotic diffeomorphisms}},\ }\href
  {https://doi.org/10.1007/JHEP09(2025)063} {\bibfield  {journal} {\bibinfo
  {journal} {JHEP}\ }\textbf {\bibinfo {volume} {2509}},\ \bibinfo {pages}
  {063}},\ \Eprint {https://arxiv.org/abs/2506.00120} {arXiv:2506.00120
  [hep-th]} \BibitemShut {NoStop}%
\bibitem [{\citenamefont {Berkovits}\ and\ \citenamefont
  {Zwiebach}(1998)}]{Berkovits:1997mc}%
  \BibitemOpen
  \bibfield  {author} {\bibinfo {author} {\bibfnamefont {N.}~\bibnamefont
  {Berkovits}}\ and\ \bibinfo {author} {\bibfnamefont {B.}~\bibnamefont
  {Zwiebach}},\ }\bibfield  {title} {\bibinfo {title} {{On the picture
  dependence of {R}amond--{R}amond cohomology}},\ }\href
  {https://doi.org/10.1016/S0550-3213(98)00132-1} {\bibfield  {journal}
  {\bibinfo  {journal} {Nucl. Phys. B}\ }\textbf {\bibinfo {volume} {523}},\
  \bibinfo {pages} {311} (\bibinfo {year} {1998})},\ \Eprint
  {https://arxiv.org/abs/hep-th/9711087} {arXiv:hep-th/9711087 [hep-th]}
  \BibitemShut {NoStop}%
\bibitem [{\citenamefont {Bergshoeff}\ \emph {et~al.}(2001)\citenamefont
  {Bergshoeff}, \citenamefont {Kallosh}, \citenamefont {Ort{\'i}n},
  \citenamefont {Roest},\ and\ \citenamefont
  {Van~Proeyen}}]{Bergshoeff:2001pv}%
  \BibitemOpen
  \bibfield  {author} {\bibinfo {author} {\bibfnamefont {E.}~\bibnamefont
  {Bergshoeff}}, \bibinfo {author} {\bibfnamefont {R.}~\bibnamefont {Kallosh}},
  \bibinfo {author} {\bibfnamefont {T.}~\bibnamefont {Ort{\'i}n}}, \bibinfo
  {author} {\bibfnamefont {D.}~\bibnamefont {Roest}},\ and\ \bibinfo {author}
  {\bibfnamefont {A.}~\bibnamefont {Van~Proeyen}},\ }\bibfield  {title}
  {\bibinfo {title} {{New formulations of ${D}=10$ supersymmetry and {D}8-{O}8
  domain walls}},\ }\href {https://doi.org/10.1088/0264-9381/18/17/303}
  {\bibfield  {journal} {\bibinfo  {journal} {Class. Quant. Grav.}\ }\textbf
  {\bibinfo {volume} {18}},\ \bibinfo {pages} {3359} (\bibinfo {year}
  {2001})},\ \Eprint {https://arxiv.org/abs/hep-th/0103233}
  {arXiv:hep-th/0103233 [hep-th]} \BibitemShut {NoStop}%
\bibitem [{\citenamefont {Hahner}(2026)}]{Hahner:2025wnf}%
  \BibitemOpen
  \bibfield  {author} {\bibinfo {author} {\bibfnamefont {F.}~\bibnamefont
  {Hahner}},\ }\bibfield  {title} {\bibinfo {title} {{On square-zero elements
  in the IIB supersymmetry algebra}},\ }\bibfield  {journal} {\bibinfo
  {journal} {Ann. H. Poincar\'e}\ }\href
  {https://doi.org/10.1007/s00023-026-01753-5} {10.1007/s00023-026-01753-5}
  (\bibinfo {year} {2026}),\ \Eprint {https://arxiv.org/abs/2511.05659}
  {arXiv:2511.05659 [math-ph]} \BibitemShut {NoStop}%
\bibitem [{\citenamefont {Hahner}\ and\ \citenamefont
  {Paquette}(2026{\natexlab{a}})}]{Hahner:2026mfg}%
  \BibitemOpen
  \bibfield  {author} {\bibinfo {author} {\bibfnamefont {F.}~\bibnamefont
  {Hahner}}\ and\ \bibinfo {author} {\bibfnamefont {N.~M.}\ \bibnamefont
  {Paquette}},\ }\bibfield  {title} {\bibinfo {title} {{Twisting BFSS \&
  IKKT}},\ }\href {https://doi.org/10.1007/JHEP07(2026)279} {\bibfield
  {journal} {\bibinfo  {journal} {JHEP}\ }\textbf {\bibinfo {volume} {2607}},\
  \bibinfo {pages} {279}},\ \Eprint {https://arxiv.org/abs/2602.22318}
  {arXiv:2602.22318 [hep-th]} \BibitemShut {NoStop}%
\bibitem [{\citenamefont {Hahner}\ and\ \citenamefont
  {Paquette}(2026{\natexlab{b}})}]{Hahner:2026xpf}%
  \BibitemOpen
  \bibfield  {author} {\bibinfo {author} {\bibfnamefont {F.}~\bibnamefont
  {Hahner}}\ and\ \bibinfo {author} {\bibfnamefont {N.~M.}\ \bibnamefont
  {Paquette}},\ }\bibfield  {title} {\bibinfo {title} {{Twisting IKKT with
  branes}},\ }\href@noop {} {\  (\bibinfo {year} {2026}{\natexlab{b}})},\
  \Eprint {https://arxiv.org/abs/2611.17270} {arXiv:2611.17270 [hep-th]}
  \BibitemShut {NoStop}%
\bibitem [{\citenamefont {Pestun}(2012)}]{Pestun:2007rz}%
  \BibitemOpen
  \bibfield  {author} {\bibinfo {author} {\bibfnamefont {V.}~\bibnamefont
  {Pestun}},\ }\bibfield  {title} {\bibinfo {title} {{Localization of gauge
  theory on a four-sphere and supersymmetric Wilson loops}},\ }\href
  {https://doi.org/10.1007/s00220-012-1485-0} {\bibfield  {journal} {\bibinfo
  {journal} {Commun. Math. Phys.}\ }\textbf {\bibinfo {volume} {313}},\
  \bibinfo {pages} {71} (\bibinfo {year} {2012})},\ \Eprint
  {https://arxiv.org/abs/0712.2824} {arXiv:0712.2824 [hep-th]} \BibitemShut
  {NoStop}%
\bibitem [{\citenamefont {Dabholkar}\ \emph {et~al.}(2011)\citenamefont
  {Dabholkar}, \citenamefont {Gomes},\ and\ \citenamefont
  {Murthy}}]{Dabholkar:2010uh}%
  \BibitemOpen
  \bibfield  {author} {\bibinfo {author} {\bibfnamefont {A.}~\bibnamefont
  {Dabholkar}}, \bibinfo {author} {\bibfnamefont {J.}~\bibnamefont {Gomes}},\
  and\ \bibinfo {author} {\bibfnamefont {S.}~\bibnamefont {Murthy}},\
  }\bibfield  {title} {\bibinfo {title} {{Quantum black holes, localization and
  the topological string}},\ }\href {https://doi.org/10.1007/JHEP06(2011)019}
  {\bibfield  {journal} {\bibinfo  {journal} {JHEP}\ }\textbf {\bibinfo
  {volume} {1106}},\ \bibinfo {pages} {019}},\ \Eprint
  {https://arxiv.org/abs/1012.0265} {arXiv:1012.0265 [hep-th]} \BibitemShut
  {NoStop}%
\bibitem [{\citenamefont {de~Wit}\ \emph {et~al.}(2018)\citenamefont {de~Wit},
  \citenamefont {Murthy},\ and\ \citenamefont {Reys}}]{deWit:2018dix}%
  \BibitemOpen
  \bibfield  {author} {\bibinfo {author} {\bibfnamefont {B.}~\bibnamefont
  {de~Wit}}, \bibinfo {author} {\bibfnamefont {S.}~\bibnamefont {Murthy}},\
  and\ \bibinfo {author} {\bibfnamefont {V.}~\bibnamefont {Reys}},\ }\bibfield
  {title} {\bibinfo {title} {{{BRST} quantization and equivariant cohomology:
  localization with asymptotic boundaries}},\ }\href
  {https://doi.org/10.1007/JHEP09(2018)084} {\bibfield  {journal} {\bibinfo
  {journal} {JHEP}\ }\textbf {\bibinfo {volume} {1809}},\ \bibinfo {pages}
  {084}},\ \Eprint {https://arxiv.org/abs/1806.03690} {arXiv:1806.03690
  [hep-th]} \BibitemShut {NoStop}%
\bibitem [{\citenamefont {Jeon}\ and\ \citenamefont
  {Murthy}(2019)}]{Jeon:2018kec}%
  \BibitemOpen
  \bibfield  {author} {\bibinfo {author} {\bibfnamefont {I.}~\bibnamefont
  {Jeon}}\ and\ \bibinfo {author} {\bibfnamefont {S.}~\bibnamefont {Murthy}},\
  }\bibfield  {title} {\bibinfo {title} {{Twisting and localization in
  supergravity: equivariant cohomology of {BPS} black holes}},\ }\href
  {https://doi.org/10.1007/JHEP03(2019)140} {\bibfield  {journal} {\bibinfo
  {journal} {JHEP}\ }\textbf {\bibinfo {volume} {1903}},\ \bibinfo {pages}
  {140}},\ \Eprint {https://arxiv.org/abs/1806.04479} {arXiv:1806.04479
  [hep-th]} \BibitemShut {NoStop}%
\bibitem [{\citenamefont {Getzler}\ and\ \citenamefont
  {Jones}(1994)}]{Getzler:1994pn}%
  \BibitemOpen
  \bibfield  {author} {\bibinfo {author} {\bibfnamefont {E.}~\bibnamefont
  {Getzler}}\ and\ \bibinfo {author} {\bibfnamefont {J.~D.~S.}\ \bibnamefont
  {Jones}},\ }\bibfield  {title} {\bibinfo {title} {{Operads, homotopy algebra
  and iterated integrals for double loop spaces}},\ }\href@noop {} {\
  (\bibinfo {year} {1994})},\ \Eprint {https://arxiv.org/abs/hep-th/9403055}
  {arXiv:hep-th/9403055 [hep-th]} \BibitemShut {NoStop}%
\bibitem [{\citenamefont {Eisenbud}(1980)}]{Eisenbud:1980}%
  \BibitemOpen
  \bibfield  {author} {\bibinfo {author} {\bibfnamefont {D.}~\bibnamefont
  {Eisenbud}},\ }\bibfield  {title} {\bibinfo {title} {{Homological algebra on
  a complete intersection, with an application to group representations}},\
  }\href {https://doi.org/10.1090/S0002-9947-1980-0570778-7} {\bibfield
  {journal} {\bibinfo  {journal} {Trans.\ Amer.\ Math.\ Soc.}\ }\textbf
  {\bibinfo {volume} {260}},\ \bibinfo {pages} {35} (\bibinfo {year}
  {1980})}\BibitemShut {NoStop}%
\end{thebibliography}%
\end{document}